\documentclass[aps,prl,twocolumn,superscriptaddress,longbibliography]{revtex4-1}
\usepackage[utf8]{inputenc}

\usepackage{graphicx}
\DeclareGraphicsExtensions{.png,.jpg,.eps,.pdf}

\usepackage{float}
\usepackage{xcolor}
\usepackage{amsmath}
\usepackage{float}
\usepackage[colorlinks=true,citecolor=blue]{hyperref}

\DeclareMathAlphabet\mathbfcal{OMS}{cmsy}{b}{n}
\usepackage{siunitx}

\begin{document}

\title{Machine-learning inference of high-order moiré modulations in van der Waals heterostructures
}

\author{Liwei Jing}
\thanks{These authors contributed equally.}
\affiliation{University of Jyväskylä, Department of Physics, FI-40014 University of Jyväskylä, Finland}

\author{Aleš Cahlík}
\thanks{These authors contributed equally.}
\affiliation{Department of Applied Physics, Aalto University, 02150 Espoo, Finland}

\author{Ziying Wang}
\thanks{These authors contributed equally.}
\affiliation{Department of Applied Physics, Aalto University, 02150 Espoo, Finland}

\author{Mohammad Amini}
\affiliation{Department of Applied Physics, Aalto University, 02150 Espoo, Finland}

\author{Büşra Gamze Arslan}
\affiliation{Department of Applied Physics, Aalto University, 02150 Espoo, Finland}

\author{Antti Karjasilta}
\affiliation{Department of Applied Physics, Aalto University, 02150 Espoo, Finland}

\author{Yuxiao Ding}
\affiliation{Department of Applied Physics, Aalto University, 02150 Espoo, Finland}

\author{Anshika Mishra}
\affiliation{Department of Applied Physics, Aalto University, 02150 Espoo, Finland}

\author{Javaria Arshad}
\affiliation{Department of Applied Physics, Aalto University, 02150 Espoo, Finland}

\author{Robert Drost}
\affiliation{Department of Applied Physics, Aalto University, 02150 Espoo, Finland}

\author{Shawulienu Kezilebieke}
\affiliation{University of Jyväskylä, Department of Chemistry, 
FI-40014 University of Jyväskylä, Finland}

\author{Peter Liljeroth}
\affiliation{Department of Applied Physics, Aalto University, 02150 Espoo, Finland}

\author{Adolfo O. Fumega}
\email{adolfo.oterofumega@aalto.fi}
\affiliation{Department of Applied Physics, Aalto University, 02150 Espoo, Finland}

\begin{abstract}
Moiré superlattices serve as a powerful tool for engineering emergent quantum phenomena in stacked two-dimensional materials. When several intrinsic length scales coexist, such as different atomic lattices or charge density wave phases, the resulting spatial patterns often display complex higher-order moiré modulations whose identification and interpretation remain challenging.
Here, we introduce a general methodology to characterize the hierarchy of spatial modulations that emerge in vdW heterostructures. A plane-wave formalism captures how primary lattice wavevectors combine into higher-order periodicities, with the weights of all orders set by two physical parameters: the strength of the nonlinear response and the interlayer coupling. We implement it in the open-source package \emph{mylattice}, which computes the exact Fourier spectrum of the model, and combine it with neural networks trained on synthetic scanning tunneling microscopy (STM) images to infer the parameters of the model directly from measured scans. Applied to STM images of epitaxially grown vdW heterostructures, the framework uncovers the high-order moiré modulations arising from the interplay of multiple length scales, enabling automated fine characterization of moiré-engineered materials.
\end{abstract}

\maketitle

\subsection{Introduction}

Van der Waals (vdW) materials have emerged as a uniquely versatile platform for engineering quantum matter, combining atomic scale confinement with the freedom to stack diverse layers into heterostructures.\cite{Geim2013,Gibertini2019,Andrei2021}
Following the isolation of graphene, numerous vdW monolayers hosting distinct orders have been realized, such as superconductors,\cite{Ugeda2015,Vao2023} magnets,\cite{Lee2016,Gong2017,Huang2017,Fei2018,Zhang2019} ferroelectrics,\cite{Cui2018,Yuan2019} or multiferroics,\cite{Song2022,Amini2024,Cahlik2026} providing a rich library of components for designer heterostructures with tailored physical properties.\cite{Kezilebieke2020,Li2021,Vao2021,Wan2023,Tao2024,Li2024,Xin2025}
In these heterostructures, moiré superlattices can arise naturally from the lattice mismatch, as well as from alloying, strain engineering, or rolled-up vdW layers.\cite{Zhao2021,FortinDeschnes2023,Ou2025,Li2024b}
Moreover, introducing a relative twist  angle between stacked two-dimensional (2D) crystals provides an additional, continuously tunable knob to generate moiré patterns that dramatically reshape the electronic properties of the system. \cite{Cao2018,CaoSC2018,Park2021,Xu2021,Yasuda2021,Woods2021,Song2021,Kim2022,Weston2022,Cai2023,Park2023,Yang2024}
Together, these approaches constitute the field of moiré engineering, aimed at designing artificial materials with tailored interactions, band structures and emergent phases, for which a quantitative control and characterization of the resulting length scales is a central objective.

Scanning tunneling microscopy (STM)\cite{doi:10.1126/science.aav1937,Li2024c,Wang2026} and scanning
transmission electron microscopy (STEM)\cite{Reidy2021, Wang2019, Liu2022,Zhang2024} provide direct access to
the real-space structure of vdW heterostructures at the atomic scale.
By applying Fourier analysis to STM images, researchers routinely extract atomic lattice constants, identify
charge-density-wave (CDW) phases, and determine the moiré periodicities driven by twist or
lattice mismatch.\cite{Nie2022,Gu2023,kzfc-39kv, Amini2024,Lai2025}
The geometry of these periodicities is well understood: treating moiré patterns as spatial beatings between reciprocal lattices yields analytic expressions for their periods and orientations, including
higher-order beatings and commensurate phases, enabling the extraction of twists and strains.\cite{Hermann2012,Zeller2014,Artaud2016,LeSter2019}
Yet, purely geometric descriptions predict only the allowed positions of Fourier components, but not their relative weights, and typically require peaks to be assigned manually. This manual approach struggles, however, when multiple length scales coexist. In systems with slightly mismatched atomic lattices, competing CDW
phases, or prominent substrate effects, the resulting patterns exhibit high-order modulations that are
difficult to identify and interpret with standard Fourier-based protocols,\cite{Li2025,Naritsuka2025,Ziying2025}
and the observed periodicities can additionally change with the scanning bias.\cite{Gambari2025}
Disentangling these intertwined features requires a framework that captures the full hierarchy of
emergent wavevectors and their relative weights, inferring the underlying parameters
directly from the experimental images. To our knowledge, such an approach has so far been missing.

\begin{figure*}[ht!]
    \centering
    \includegraphics[width =1 \textwidth]{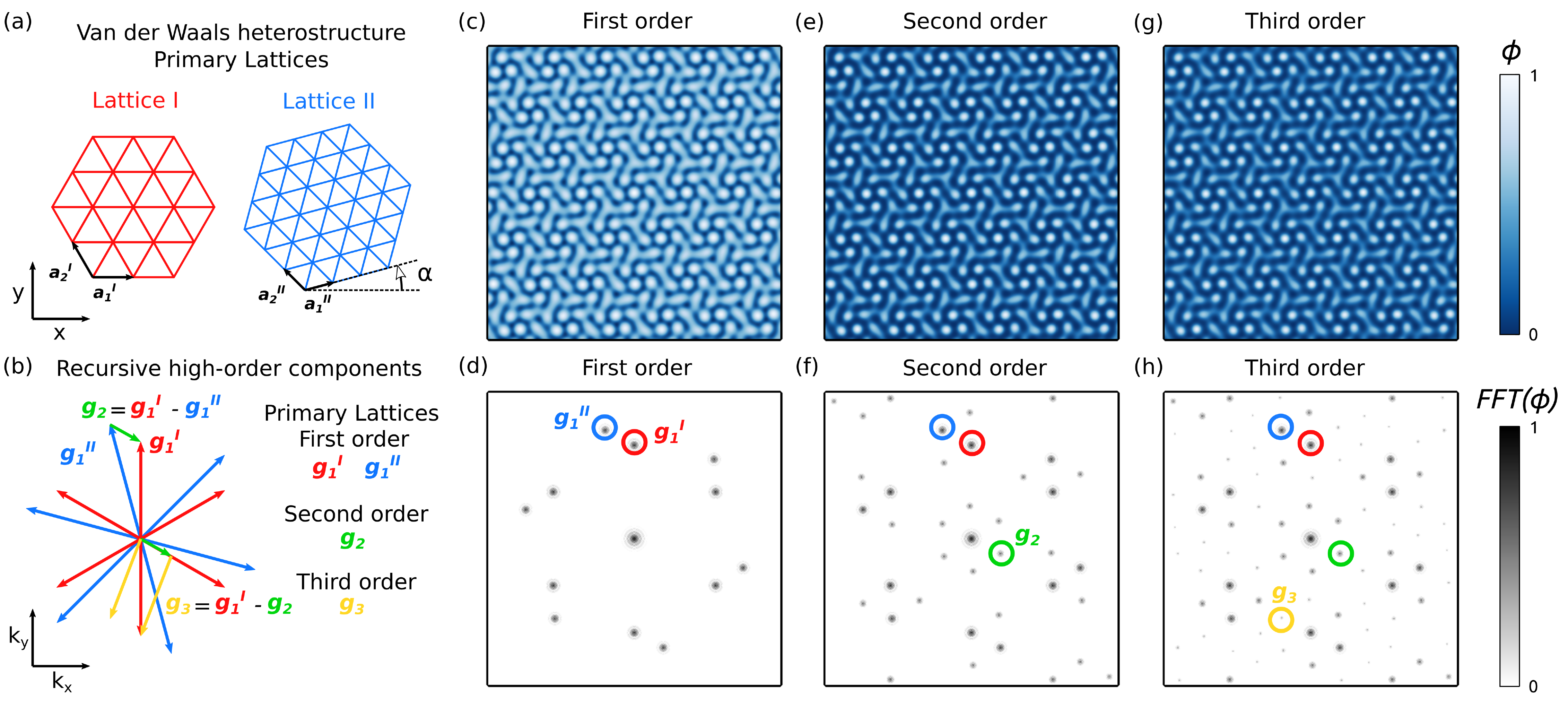}
    \caption{(a) Two triangular lattices stacked with a twist angle $\alpha=15^{\circ}$ ($a^{I}=6$~\AA, $a^{II}=5$~\AA; $A_{I}=1$, $A_{II}=0.62$, $\beta=0.32$ and $\gamma=1$ in Eq.~(\ref{eq:total_density})). (b) Wavevectors: first-order $\mathbf{g}_1^{I}$ and $\mathbf{g}_1^{II}$ (the six primitive reciprocal vectors of each lattice), second-order $\mathbf{g}_2$ from their differences, and third-order $\mathbf{g}_3$ from the primary and second-order ones. (c,e,g) Real-space density including the orders up to one, two, and three, and (d,f,h) their Fourier transforms (FFT): moiré and satellite peaks appear as higher orders are included.}
    \label{fig:theory_example}
\end{figure*}

In this work, we introduce a systematic methodology to disentangle the high-order moiré modulations generated by the interplay of multiple periodic components. By employing a plane-wave expansion, we describe how primary lattice and CDW wavevectors combine into a hierarchy of higher-order modulations. We implement this physical modeling in the open-source package \emph{mylattice}~\cite{mylattice2026}, coupling it with a machine-learning (ML) routine that extracts the underlying parameters of the model directly from STM images. Ultimately, we demonstrate this approach on a diverse series of vdW heterostructures grown by molecular beam epitaxy (MBE) and imaged by STM. Our results reveal the origin of complex higher-order moiré patterns across various material systems, laying the groundwork for rational moiré design.

\subsection{Theoretical modeling of high-order spatial modulations in van der Waals heterostructures}

We model a vdW heterostructure as the superposition of several 2D periodic components, such as atomic lattices or CDWs, each described by a finite set of plane waves. We label the primary lattices \( \ell \) using Roman numerals (\(I\), \(II\), \dots), or by their material composition in the experiments, while using Arabic numerals for the order of the modulations. For geometric quantities (\(a^{\ell}\), \(\mathbf{a}_{i}^{\ell}\), \(\mathbf{g}_{1}^{\ell}\), \(\mathcal{G}^{\ell}\)) the lattice label \( \ell \) appears as a superscript, leaving the subscript free for the vector index or order. For amplitudes and fields (\(A_{\ell}\), \(\phi_{\ell}\)) \( \ell \) appears as a subscript so these terms can be raised to powers without notational confusion. Each primary lattice is defined by its primitive vectors \( \mathbf{a}_{1}^{\ell} \) and \( \mathbf{a}_{2}^{\ell} \), which may differ in lattice constant magnitude, symmetry, or orientation; a twist angle \( \alpha \) is introduced as a rotation of these vectors (Fig.~\ref{fig:theory_example}a). Defining the reciprocal vectors via \(\mathbf{b}_{i}^{\ell}\cdot\mathbf{a}_{j}^{\ell}=2\pi\delta_{ij}\), the first-order wavevectors of lattice \(\ell\) form the set
$\mathcal{G}^{\ell}
=
\left\{
h\,\mathbf{b}_{1}^{\ell}
+k\,\mathbf{b}_{2}^{\ell}
\right\}$,
where the integers \(h\) and \(k\) select the reciprocal shell considered (for a triangular lattice, the first shell contains its six shortest reciprocal vectors). We write \(\mathbf{g}_{1}^{\ell}\) for a wavevector of \(\mathcal{G}^{\ell}\).
Combinations of these wavevectors generate additional length scales. An \(n\)-th order wavevector is constructed as the sum of the \(n\) first-order wavevectors chosen from any lattice: $
\mathbf{g}_{n}=\mathbf{g}_{1}'+\mathbf{g}_{1}''+\cdots
\quad(n\ \text{terms})$, $\mathbf{g}_{1}',\mathbf{g}_{1}'',\ldots\in\bigcup_{\ell}\mathcal{G}^{\ell}$.
Because every set contains \(\pm\mathbf{g}_{1}^{\ell}\), the second-order wavevectors $
\mathbf{g}_{2}$ include the differences \(\mathbf{g}_{1}^{I}-\mathbf{g}_{1}^{II}\) of two lattices, the conventional moiré wavevectors of mismatched or twisted lattices \cite{Hermann2012,LeSter2019}. Furthermore, because the summed terms can belong to the same lattice or to different ones, this construction yields both single-lattice harmonics and multi-lattice interference components. A specific wavevector may even arise from multiple distinct combinations (Fig.~\ref{fig:theory_example}b), capturing the higher-order beatings and commensurate phases of two lattices \cite{Zeller2014,Artaud2016}.
In real space, every primary lattice contributes a plane-wave field

\begin{equation}
\phi_{\ell}(\mathbf{r})
=
\frac{A_{\ell}}{2}
\sum_{\mathbf{g}_{1}\in\mathcal{G}^{\ell}}
\,
\sum_{\boldsymbol{\tau}\in\mathcal{B}^{\ell}}
\exp\left[
i\mathbf{g}_{1}
\cdot
\left(\mathbf{r}-\boldsymbol{\tau}\right)
\right],
\label{eq:primary_density}
\end{equation}
where \(A_{\ell}\) is its amplitude and \(\mathcal{B}^{\ell}\) its set of basis positions \(\boldsymbol{\tau}\). The factor \(1/2\) ensures that each \(\pm\mathbf{g}_{1}\) pair forms a cosine of amplitude \(A_{\ell}\). In the context of STM, \(A_{\ell}\) represents the effective weight of each periodicity in the measured signal, which includes the bias dependence of the local density of states, the spectral weight of each lattice or charge order, and the attenuation of subsurface layers. The total first-order field is simply the sum over the primary lattices,

\begin{equation}
\Phi(\mathbf{r})
=
\sum_{\ell}
\phi_{\ell}(\mathbf{r}).
\end{equation}

Higher-order modulations arise from products of these fields. We distinguish self contributions \(S_{n}\), which involve a single primary lattice, from cross contributions \(C_{n}\), which involve at least two distinct primary lattices,
\begin{equation}
S_{n}(\mathbf{r})
=
\sum_{\ell}
\phi_{\ell}(\mathbf{r})^{n},
\qquad
C_{n}(\mathbf{r})
=
\Phi(\mathbf{r})^{n}-S_{n}(\mathbf{r}),
\label{eq:self_cross}
\end{equation}
so that \(C_{n}\) collects all the products in the expansion of \(\Phi^{n}\) that mix different lattices, along with their multinomial weights (for two lattices, \(C_{2}=2\phi_{I}\phi_{II}\)).

A nonlinear response \(F\) of the total field contains \(\Phi^{n}=S_{n}+C_{n}\) at every order, weighting self and cross contributions equally, whereas independent responses of each primary lattice alone contain only self contributions. Adopting the exponential response \(F(x)=(e^{\beta x}-1)/\beta\), we combine both as

\begin{equation}
\phi(\mathbf r)
=
\gamma\,F\big(\Phi(\mathbf r)\big)
+
(1-\gamma)\sum_{\ell}F\big(\phi_\ell(\mathbf r)\big),
\label{eq:law}
\end{equation}
whose expansion up to order \(N\) yields the real-space density

\begin{equation}
\phi(\mathbf{r})
=
\sum_{n=1}^{N}
\frac{\beta^{n-1}}{n!}
\left[
S_{n}(\mathbf{r})
+
\gamma\,C_{n}(\mathbf{r})
\right].
\label{eq:total_density}
\end{equation}

Self contributions generate the harmonics of the individual primary lattices, whereas cross contributions encode the interference between distinct periodicities and produce the moiré and higher-order mixed modulations. Two parameters set their relative weights across all orders. The nonlinearity \(\beta\), motivated by the exponential dependence of the tunneling current on the local barrier height and tip-sample distance, gives the higher orders a natural factorial decrease. The coupling \(\gamma\) weighs the cross contributions relative to the self contributions: \(\gamma=1\) corresponds to a single nonlinear response of the total field, arising either from the measurement process or from the electronic response to the combined potential; \(\gamma>1\) indicates cross contributions exceeding such a common response, for instance due to hybridization, charge transfer or structural relaxation; \(\gamma<1\) reflects partly separate tunneling channels to the tip, such as layers at different distances or distinct orbitals; and for \(\gamma=0\) no moiré modulations appear. Consequently, the interlayer interaction is not quantified by \(\gamma\) alone, as it also sets the primary amplitudes \(A_\ell\). 

For two primary lattices, \(I\) and \(II\), the second- and third-order terms of Eq.~(\ref{eq:total_density}) are
$\frac{\beta}{2}\left(\phi_{I}^{2}+\phi_{II}^{2}+2\gamma\,\phi_{I}\phi_{II}\right)$ and
$\frac{\beta^{2}}{6}\left[\phi_{I}^{3}+\phi_{II}^{3}+3\gamma\left(\phi_{I}^{2}\phi_{II}+\phi_{I}\phi_{II}^{2}\right)\right]$.
While \(\phi_I^2\) contains only wavevectors of lattice \(I\), the product \(\phi_I\phi_{II}\) generates \(\mathbf{g}_{1}^{I}\pm\mathbf{g}_{1}^{II}\), and the third-order cross terms \(2\mathbf{g}_{1}^{I}\pm\mathbf{g}_{1}^{II}\) and \(\mathbf{g}_{1}^{I}\pm2\mathbf{g}_{1}^{II}\), together with combinations of inequivalent vectors within each set. Every Fourier peak can thus be classified by its order and by whether it is a self-harmonic or an inter-lattice mixing component.
Figures~\ref{fig:theory_example}c,e,g show the densities of the bilayer from Fig.~\ref{fig:theory_example}a truncated at first, second, and third order. The corresponding FFTs (Fig.~\ref{fig:theory_example}d,f,h) reveal the progressive emergence of moiré and satellite peaks, reproducing the hierarchy of Fourier components observed in STM experiments. For a single primary lattice, the self-harmonics reproduce the Bragg peaks of higher Brillouin zones (Supplementary Section~S1).

We have implemented this framework in the open-source Python package \emph{mylattice}~\cite{mylattice2026}. It constructs arbitrary two-dimensional lattices with their bases and orientations, computing real-space densities and Fourier spectra up to any order with independent control over \(A_{\ell}\), \(\beta\) and \(\gamma\). Moreover, \emph{mylattice} evaluates the exact Fourier spectrum of Eq.~(\ref{eq:total_density}), namely the wavevector, order and coefficient of every harmonic,  allowing the vacuum (tip-sample) decay of the STM signal to be applied at each harmonic's true wavevector (Supplementary Section~S2).

\begin{figure*}[tp]
    \centering
    \includegraphics[width=\textwidth]{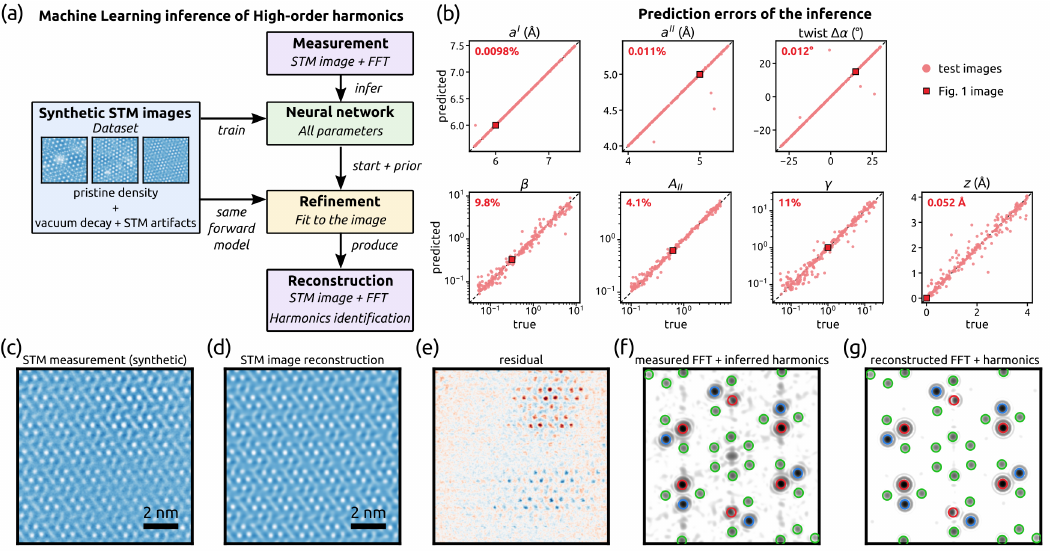}
    \caption{Neural-network inference plus refinement of the model parameters.
    (a) Workflow: synthetic images from Eq.~(\ref{eq:total_density}) with vacuum decay and STM artifacts train a two-branch neural network (real space and Fourier power), which estimates all parameters of a measured image with their uncertainties; the estimate is refined against the image by gradient descent with the same forward model and the network posterior as prior, and the image is reconstructed with its harmonics identified.
    (b) Predicted versus true values on 256 independent synthetic test images, with the estimate for (c) and its calibrated 68\% interval; numbers: median errors.
    (c) Synthetic measurement: the third-order image of Fig.~\ref{fig:theory_example} with STM artifacts and noise; (d) reconstruction and (e) residual; (f) Fourier power of (c) with the inferred harmonics (lattice I red, II blue, second order green) and (g) of the reconstruction.}
    \label{fig:ml}
\end{figure*}

\subsection{Machine-learning inference of the model parameters}
\label{sec:ml}

Comparing simulated and measured images by eye becomes impractical when several lattices and harmonic orders contribute. We therefore invert the model automatically: from an STM image we infer the lattice constants $a^\ell$ and orientations $\alpha^\ell$ of all primary lattices, their amplitudes $A_\ell$, the nonlinear parameters $\beta$ and $\gamma$, and an effective tip--sample distance $z$. The distance $z$ enters through the vacuum decay of every Fourier component in the Tersoff--Hamann
approximation~\cite{Tersoff1983,Tersoff1985}, $D(q)=\exp[-z\,q^2/(\sqrt{4\kappa^2+q^2}+2\kappa)]$ with $\kappa=0.512\sqrt{\varphi_W/{\rm eV}}$~\AA$^{-1}$ ($\varphi_W$ the work function; Supplementary Section~S2). Because the images are normalized, the rescaling $(A_\ell, \beta)\to(\lambda A_\ell, \beta/\lambda)$ leaves them unchanged; we fix this gauge by setting $A=1$ for a reference lattice.

The workflow is illustrated in Fig.~\ref{fig:ml}a. Deep neural networks can extract structural information directly from atomically resolved microscopy images, such as the positions of atoms and defects~\cite{Ziatdinov2017} or the Bravais lattice~\cite{Choudhary2021}. Here, a convolutional network with a real-space and a Fourier branch is trained once for a given system and field of view via simulation-based inference~\cite{Cranmer2020,Karjalainen2023,Lupi_2025,Netta_2026,Lupi_2026}. The training set consists of synthetic images \cite{Cranmer2020} generated from the exact harmonic spectrum of Eq.~(\ref{eq:total_density}) and corrupted with randomly drawn artifacts present in real STM images~\cite{Tobin2017,Joucken2022}, including noise, scan-line artifacts, tip changes, adsorbates, and drift (Supplementary Section~S3). 
Applied to a measured image, it predicts every parameter with its uncertainty within seconds. Its geometric accuracy reaches about 0.1\% in the lattice constants and a few hundredths of a degree in the angles (a few tenths in experimental images), which is insufficient on its own to accurately position the high-order moir\'e pattern, highly sensitive to the twist angle, across the full field of view. 
The network estimate is therefore refined against the image, which completes the neural-network inference plus refinement used throughout this work. Specifically, the lattice registries are extracted from the phases of the images' Fourier coefficients, and all parameters are optimized by gradient descent on both the logarithmic power spectrum and the real-space image with the same forward model, with the network posterior acting as a prior on the amplitudes, $\beta$, $\gamma$, and $z$. Geometries that produce identical moir\'e harmonics (moir\'e twins of a lattice visible only through its cross terms) are refined in turn, and the one that best explains the image is retained (details of the procedure in Supplementary Section~S4). Lattices known from complementary measurements can be held fixed, and alternative models, such as a CDW along different directions, are compared by refining each of them from the same estimate.

We benchmark the procedure on the system of Fig.~\ref{fig:theory_example}, using a network trained for arbitrary pairs of triangular lattices ($a^{I}\in[5.6,7.5]$~\AA, $a^{II}\in[4.0,5.4]$~\AA, arbitrary orientation, $A_{II}\in[0.1,5]$, $\beta\in[0.05,8]$, $\gamma\in[0.05,20]$, $z\in[0,4]$~\AA, third order). Across 256 test images (Fig.~\ref{fig:ml}b), the inference recovers the lattice constants with median errors of 0.01\%, the twist angle within $0.012^\circ$, $A_{II}$ within 4\%, $\beta$ and $\gamma$ within 10\% and 12\%, and $z$ within 0.05~\AA.
On a representative synthetic measurement, the image of Fig.~\ref{fig:theory_example}g corrupted with STM artifacts and noise (Fig.~\ref{fig:ml}c--g), it recovers the lattice constants within 0.05\%, the twist angle within $0.014^\circ$, $A_{II}$, $\beta$ and $\gamma$ within 0.1\%, 3\% and 0.6\%, and $z$ within 0.003~\AA. The reconstruction achieves a correlation of 0.94 in real space and 0.96 in the logarithmic power spectrum, leaving only the artifacts and the noise in the residual. Across the test set, the median errors of $A_{II}$, $\beta$ and $\gamma$ grow from 3\%, 6\% and 8\% for the third of the images with the least noise (white noise of 0.02--0.06 times the standard deviation of the image) to 6\%, 17\% and 16\% for the noisiest third (0.2--0.8).

Two practical limitations are worth noting. First, a lattice seen only through its cross terms, such as a substrate lacking visible Bragg peaks, enters the image solely through the product of its amplitude and $\gamma$; consequently, only this product can be determined unless the primary lattice is known independently. Second, because vacuum decay and any instrumental broadening of width $\sigma$ act almost identically on the observable wavevectors (Supplementary Fig.~S2), $z$ represents an effective decay length; measurements at multiple tip heights would allow it to be treated as an independent input.

\subsection{Experimental analysis of high-order modulations in van der Waals heterostructures}

\begin{figure}[t!]
    \centering
    \includegraphics[width =\columnwidth]{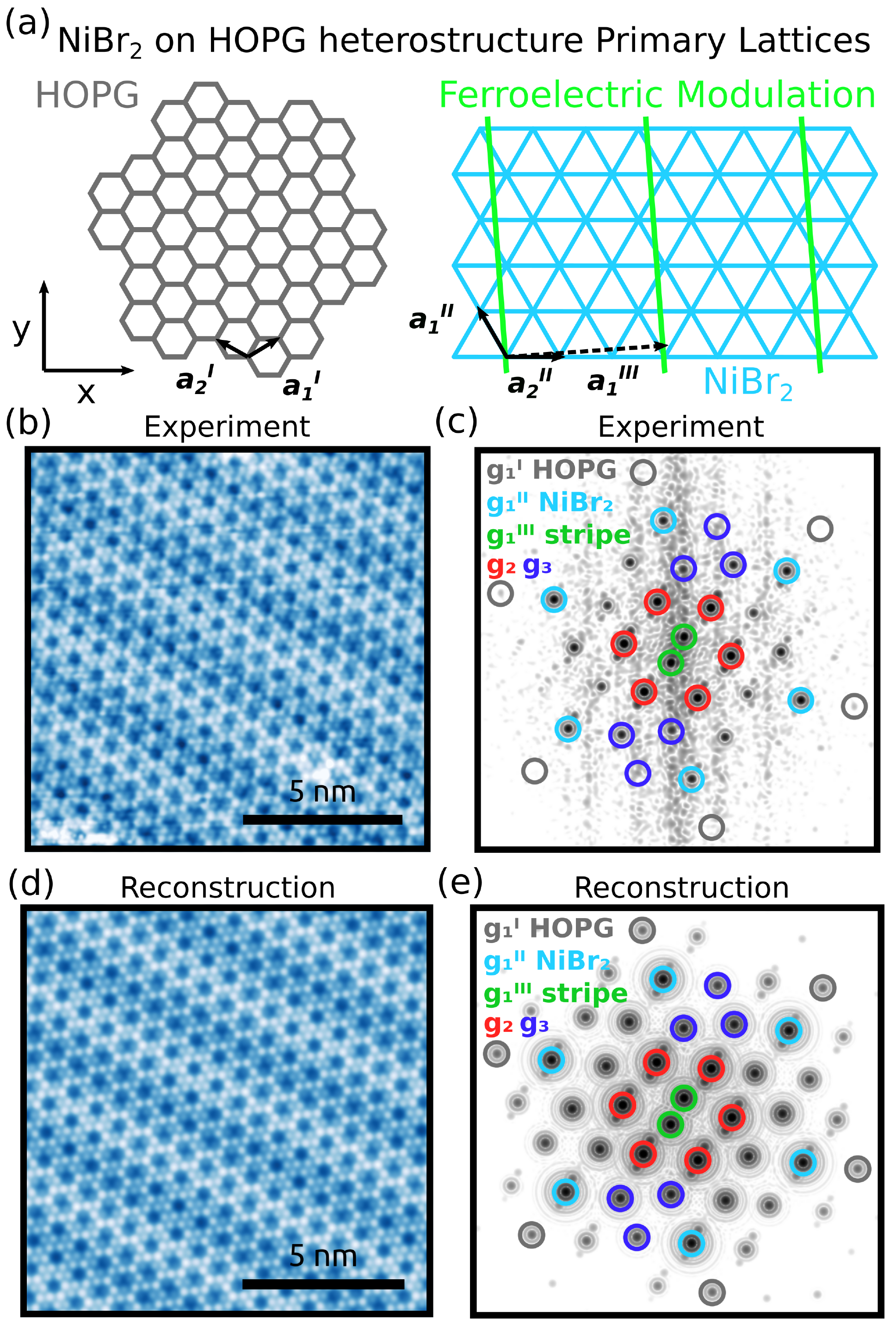}
    \caption{(a) Sketch of multiferroic NiBr$_2$ on HOPG. (b) Atomic-resolution STM image of a NiBr$_2$ monolayer on HOPG (\SI{-1.75}{\volt}, \SI{68}{\pico\ampere}), showing the threefold symmetry of the top bromine layer and the stripe modulation associated with the multiferroic order, and (c) its FFT, with the peaks of NiBr$_2$ (cyan), HOPG (grey), the stripe (green), the moiré wavevectors (red) and representative third-order harmonics (blue); all first-order peaks and a few higher-order harmonics above the noise of the measurement are circled. (d) Reconstruction from the parameters inferred by neural-network inference plus refinement (Fig.~\ref{fig:ml}) and (e) its FFT, with the same color code and the same harmonics circled.}
    \label{fig:nibr2}
\end{figure}

To exemplify this framework, we apply it to several experimental systems. The first, in Fig.~\ref{fig:nibr2}, is NiBr$_2$ grown on highly oriented pyrolytic graphite (HOPG). Monolayer NiBr$_2$ on HOPG was recently identified as a type-II multiferroic, in which a spin-spiral magnetic ground state generates a ferroelectric polarization \cite{Cahlik2026}. The atomic-resolution STM image in Fig.~\ref{fig:nibr2}b resolves the threefold symmetry of the top bromine layer alongside a prominent stripe modulation, directly linked to the magnetic and ferroelectric order. In its FFT (Fig.~\ref{fig:nibr2}c), the strongest peaks correspond to the bromine lattice (cyan circles), accompanied by faint peaks of the HOPG substrate (grey), the stripe periodicities (green), the moiré wavevectors of the mismatched HOPG and NiBr$_2$ lattices (red) and third-order harmonics (blue).
The ML inference (third order, with HOPG, NiBr$_2$ and the stripe as primary lattices) reconstructs the image with correlations of 0.91 in real space and 0.98 in the logarithmic power spectrum, reproducing all the circled peaks (Fig.~\ref{fig:nibr2}d,e),
and gives lattice constants of $2.4183\pm0.0003$~\AA\ for HOPG and $3.3595\pm0.0004$~\AA\ for NiBr$_2$ in the length
scale of the image. 
The slight deviation between the extracted HOPG lattice constant and the literature value (2.4617 Å) is most likely related to a small error in the STM scanner calibration.\cite{Howe2003}
Their ratio, $a^{\rm NiBr_2}/a^{\rm HOPG}=1.3892\pm0.0002$, does not depend on the calibration of
the scanner; calibrating the image with the lattice constant of graphite, 2.461~\AA, gives $a^{\rm NiBr_2}=3.419$~\AA,
a moir\'e wavelength of $2\pi/|q|=$7.40~\AA\ and a stripe period of 27.0~\AA, with a twist angle of $4.555\pm0.009^\circ$ between
NiBr$_2$ and HOPG. Finally, the extracted coupling $\gamma=1.11$ (1.04--1.19) shows that the moiré and higher-order harmonics arise from a common nonlinear response of the total field, accompanied by a strong nonlinearity $\beta=6.0$ (5.3--6.8).

\begin{figure}[t!]
    \centering    \includegraphics[width=\columnwidth]{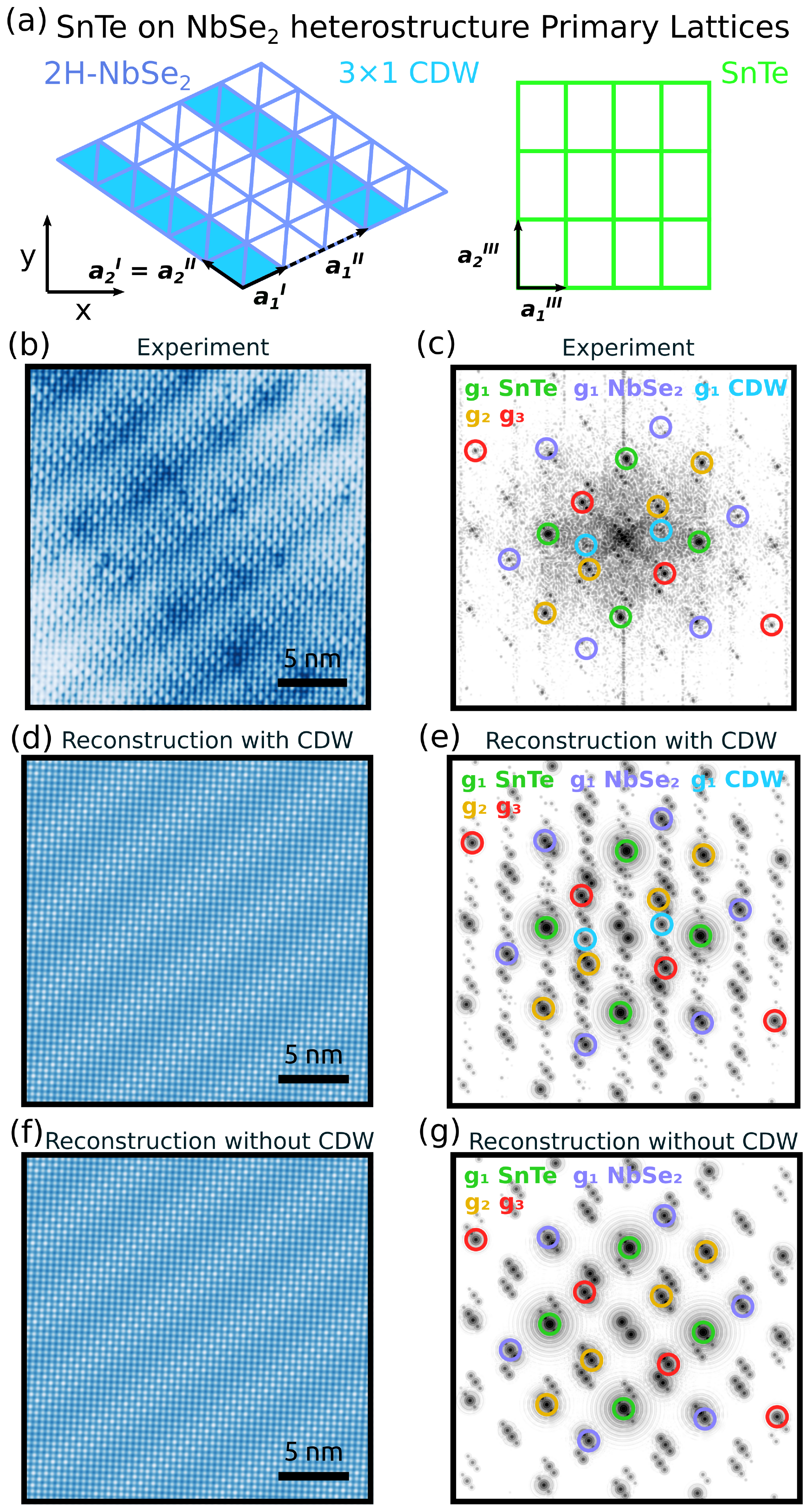}
    \caption{Relaxed bilayer SnTe on 2H-NbSe$_2$. \textbf{(a)} Primary lattices: triangular NbSe$_2$ with a unidirectional $3\times1$ CDW (cyan stripes; supercell $\mathbf a_1^{(II)}=3\mathbf a_1^{(I)}$, $\mathbf a_2^{(II)}=\mathbf a_2^{(I)}$) and rectangular SnTe on top. \textbf{(b)} Atomic-resolution STM image of bilayer SnTe on freshly cleaved 2H-NbSe$_2$ (\SI{20}{\milli\volt}, \SI{200}{\pico\ampere}), with stripe-like modulations of the atomic contrast, and \textbf{(c)} its FFT: Bragg peaks of SnTe (green) and NbSe$_2$ (purple), CDW peaks of NbSe$_2$ (cyan), and representative second- (yellow) and third-order (red) harmonics above the noise of the measurement. \textbf{(d,f)} Reconstructions from the parameters inferred by neural-network inference plus refinement (Fig.~\ref{fig:ml}; fifth order, $3\times1$ CDW) with and without the CDW, and \textbf{(e,g)} their FFTs.}
    \label{fig:snte_nbse2}
\end{figure}

The second example is relaxed bilayer SnTe on 2H-NbSe$_2$ (Fig.~\ref{fig:snte_nbse2}). Bilayer SnTe on NbSe$_2$ can undergo a transition from a topologically nontrivial to a trivial semiconducting state, controlled by the growth temperature and post-annealing time.\cite{Jing2026} In the tensile regime, the bilayer islands lose their edge states and exhibit a clear stripe-like modulation of the atomic lattice (Fig.~\ref{fig:snte_nbse2}b). At the imaging bias of 20~mV, the tip still detects the CDW of the 2H-NbSe$_2$ substrate.\cite{Pasztor2021} The primary lattices and CDW peaks are highlighted in the FFT (Fig.~\ref{fig:snte_nbse2}c); since bilayer SnTe essentially follows the monolayer structure during epitaxial growth,\cite{Jing2026} we model the system as monolayer SnTe on monolayer NbSe$_2$ and extract the parameters of a fifth-order model by neural-network inference plus refinement. 
In the uncalibrated image scale, the inferred lattice constants are $a^{\rm SnTe}=4.3063\pm0.0025$~\AA\ and $b^{\rm SnTe}=4.4825\pm0.0025$~\AA\ for SnTe and $a^{\rm NbSe_2}=3.3562\pm0.0018$~\AA\ for NbSe$_2$. Calibrating the image against the 2H-NbSe$_2$ lattice constant (3.444~\AA) yields $a^{\rm SnTe}=4.419$~\AA\ and
$b^{\rm SnTe}=4.600$~\AA\, while the rectangular distortion of SnTe $b^{\rm SnTe}/a^{\rm SnTe}=1.0409\pm0.0008$, is independent of scanner calibration.
The image does not support a $3\times3$ (triple-$\mathbf q$) CDW of NbSe$_2$; instead, only the CDW wavevector aligned with the visible NbSe$_2$ Bragg direction carries weight, indicating a unidirectional, commensurate $3\times1$ CDW , as previously reported for strained NbSe$_2$~\cite{Soumyanarayanan2013,Gao2018}. Indeed, only the CDW peaks along that direction rise above the noise in the FFT, and when a commensurate $3\times1$ CDW is refined independently along each of the three NbSe$_2$ lattice directions, this direction yields the largest amplitude and best fit to the data. The resulting reconstruction correlates with the image at 0.65 in real space and 0.93 in the logarithmic power spectrum, with a CDW amplitude equal to 13\% of that of NbSe$_2$ (Fig.~\ref{fig:snte_nbse2}d--g). The stripe-like contrast and most of the FFT peaks, up to fourth order, arise from moir\'e harmonics of SnTe and NbSe$_2$, whereas the weak CDW contributes only the peaks at $\pm\mathbf q_{\rm CDW}$ (cyan circles) and barely alters the real-space image. %Scans at several biases or tip heights would confirm its CDW origin.
The extracted coupling $\gamma=0.41$ (0.30--0.56) lies below one, indicating that the cross terms are not enhanced over a common response, and the buried NbSe$_2$ may contribute partly through a separate tunneling channel, at a larger tip--sample distance. 
The moir\'e harmonics therefore arise primarily from the same strong nonlinearity, $\beta=5.5$ (4.8--6.4), that generates the SnTe harmonics, while the interaction with the metallic NbSe$_2$ enters mainly through its surface amplitude and through $\beta$. 
Relaxed bilayer SnTe on NbSe$_2$ thus forms a higher-order moir\'e structure, possibly accompanied by a nematic CDW in the substrate.

\begin{figure}[t!]
    \centering
    \includegraphics[width =\columnwidth]{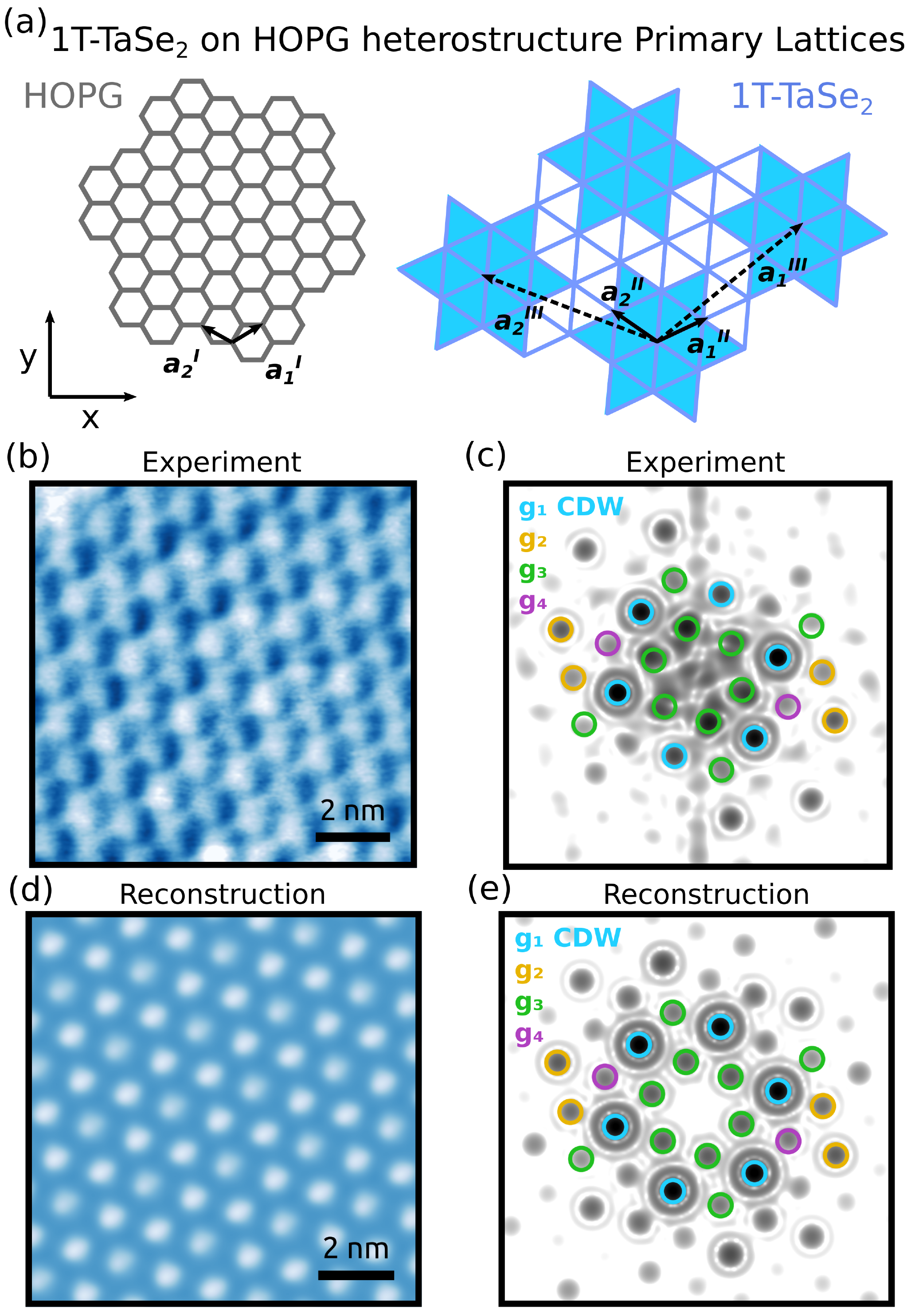}
    \caption{(a) Primary lattices of 1T-TaSe$_2$ on HOPG: HOPG, and TaSe$_2$ with its $\sqrt{13}\times\sqrt{13}$ CDW (stars of David). (b) Topography of 1T-TaSe$_2$ (\SI{-200}{\milli\volt}, \SI{10}{\pico\ampere}) and (c) its FFT. (d) Reconstruction from the parameters inferred by neural-network inference plus refinement (Fig.~\ref{fig:ml}; fourth order, CDW as amplitude reference, TaSe$_2$ and HOPG tied to it at their known geometry) and (e) its FFT. Circles: first-order CDW peaks (cyan), the inner $\sqrt3$-type ring of third-order harmonics $\mathbf g_1^{\rm HOPG}-\mathbf g_1^{\rm TaSe_2}-\mathbf q_{\rm CDW}$ (green), and representative second- (yellow; the higher CDW shells), third- (green) and fourth-order harmonics (magenta), at the same positions in (c) and (e); peaks produced at several orders are colored by the lowest one.}
    \label{fig:tase2}
\end{figure}

The third example is a monolayer of 1T-TaSe$_2$ on HOPG (Fig.~\ref{fig:tase2}), a quantum spin liquid candidate in which the substrate induces a $\sqrt3\times\sqrt3$ modulation of the star-of-David CDW.\cite{Ziying2025} The FFT of the topographic map (Fig.~\ref{fig:tase2}c) shows the peaks of the $\sqrt{13}\times\sqrt{13}$ CDW along with its higher shells and a weaker inner ring at $|\mathbf q_{\rm CDW}|/\sqrt3$ rotated by $30^\circ$, while neither the TaSe$_2$ nor the HOPG Bragg peaks are visible. In our framework, this ring corresponds to the third-order harmonic $\mathbf g_1^{\rm HOPG}-\mathbf g_1^{\rm TaSe_2}-\mathbf q_{\rm CDW}$, which coincides with the $\sqrt3\times\sqrt3$R$30^\circ$ vector of the CDW lattice for $a_{\rm HOPG}/a_{\rm TaSe_2}=0.703$ and a twist angle of $0.89^\circ$, close to the ratio of graphite on TaSe$_2$ ($2.461/3.477=0.708$). The $\sqrt3$ modulation is therefore a near-commensurate, high-order moir\'e effect of the substrate rather than an additional periodicity; small deviations from this condition split the $\sqrt3$ peaks into trimers.

For the ML inference, we use the CDW as the amplitude reference and fix TaSe$_2$ and HOPG to it at their known geometry\cite{Ziying2025} ($\sqrt{13}\times\sqrt{13}$R$13.9^\circ$ for TaSe$_2$; $a_{\rm HOPG}/a_{\rm TaSe_2}=0.7055$ and a twist angle of $0.95^\circ$ for HOPG), allowing the procedure to determine the CDW geometry, the amplitudes, $\beta$, $\gamma$ and $z$ within a fourth-order model. The reconstruction (Fig.~\ref{fig:tase2}d,e) reproduces the round CDW maxima and the CDW peaks with their higher shells achieving correlations of 0.62 in real space and 0.96 in the logarithmic power spectrum. It yields a weak TaSe$_2$ atomic amplitude (0.23 of that of the CDW), as expected for a topographic image that does not resolve the atomic lattice. The extracted coupling $\gamma\approx11$, determined only within a factor of about two (median error of 50\% on synthetic test images of this system), suggests cross contributions enhanced over a common nonlinear response, consistent with a substrate-driven modulation of the CDW. However, $\gamma$ remains correlated with the HOPG amplitude, since HOPG enters only through cross terms. The $\sqrt3$ ring is predicted at the measured positions but with roughly eight times lower power than experimentally observed, causing the reconstruction to underestimate the intensity modulation between neighboring stars.

\subsection{Conclusions}

We have introduced a general framework to identify and characterize the high-order moir\'e modulations that arise when several periodic components coexist in a van der Waals heterostructure. Using a plane-wave expansion, the model organizes all spatial frequencies into a hierarchy of self and cross harmonics of the primary lattices and charge orders, whose relative weights at every order are governed by just two physical parameters: the nonlinearity $\beta$ and the coupling $\gamma$ between components. Implemented in the open-source package \emph{mylattice}, the model provides the exact Fourier spectrum of an STM image, including the vacuum decay of every harmonic, and enables direct inversion from experimental data. A neural network trained on synthetic STM images with realistic artifacts estimates all parameters within seconds, and subsequent refinement against the experimentally obtained image achieves a geometric accuracy of roughly 0.01\%.
Applied to three distinct epitaxial heterostructures, this framework successfully assigns every observed Fourier peak to its origin and order while quantifying how the underlying periodicities combine. In NiBr$_2$ on HOPG, where all primary lattices are resolved, the first-order peaks constrain the geometry and the higher-order harmonics determine the $\beta$ and $\gamma$, revealing that the entire moir\'e pattern arises from a common nonlinear response of the total field without requiring additional interaction terms.
In SnTe on NbSe$_2$, the harmonic hierarchy clearly separates the moir\'e harmonics responsible for the stripe-like overlayer contrast from the weak CDW peaks of the buried substrate. 
In 1T-TaSe$_2$ on HOPG, the $\sqrt3$ modulation of the CDW, seemingly an additional periodicity, is identified as a near-commensurate third-order harmonic involving the TaSe$_2$ lattice and the graphite substrate, neither of which is directly visible in the image. These results underscore an important implication for scanning probe studies: apparent superstructures in heterostructures should be systematically tested against the harmonic hierarchy of their constituent lattices before being attributed to new electronic phases.
Since each network is trained once per system and the inference runs in seconds on standard hardware, this methodology can be integrated routinely into STM analysis. By turning the interpretation of complex, multi-scale patterns into a fast, quantitative procedure, our framework provides a practical foundation for rational moiré engineering and the design of artificial quantum materials built on the interplay of multiple length scales.

\subsection*{Data availability statement}

The STM images analyzed in this work and the trained neural networks are openly available on Zenodo at \url{https://doi.org/10.5281/zenodo.25234341}~\cite{mylattice_data2026}. The computational package \emph{mylattice}, including the machine-learning inference, is openly available on GitHub at \url{https://github.com/AdolfoOFumega/mylattice}, and version 0.4.0 is archived on Zenodo at \url{https://doi.org/10.5281/zenodo.25234175}~\cite{mylattice2026}. All other data that support the findings of this study are included within the article.

\subsection*{Use of AI tools}
We used Claude Code (Anthropic), with the Opus 5.5 model, for code debugging, optimization, and proofreading.

\subsection*{Acknowledgements}

We thank Greta Lupi and Jose L. Lado for fruitful discussions.
This work was supported by the Research Council of Finland Project Nos. 369367, 371757, 370911, the Finnish Quantum Flagship project no.~358877, and the Finnish Centre of Excellence in Quantum Materials QMAT no.~374166, Finnish Ministry of Education and Culture through the Quantum Doctoral Education Pilot Program (QDOC VN/3137/2024-OKM-4), EU Horizon Europe Marie Skłodowska-Curie Actions 101154353, and the European Research Council (ERC-2023-AdG GETREAL, no.~101142364). We acknowledge the computational resources provided by the Aalto Science-IT project.

\bibliography{biblio}

\end{document}

\title{Supplementary Information: Machine-learning inference of high-order moiré modulations in van der Waals heterostructures
}

\author{Liwei Jing}
\thanks{These authors contributed equally.}
\affiliation{University of Jyväskylä, Department of Physics, FI-40014 University of Jyväskylä, Finland}

\author{Aleš Cahlík}
\thanks{These authors contributed equally.}
\affiliation{Aalto University, Department of Applied Physics, 00076 Aalto, Finland}

\author{Ziying Wang}
\thanks{These authors contributed equally.}
\affiliation{Aalto University, Department of Applied Physics, 00076 Aalto, Finland}

\author{Mohammad Amini}
\affiliation{Department of Applied Physics, Aalto University, 02150 Espoo, Finland}

\author{Büşra Gamze Arslan}
\affiliation{Department of Applied Physics, Aalto University, 02150 Espoo, Finland}

\author{Antti Karjasilta}
\affiliation{Department of Applied Physics, Aalto University, 02150 Espoo, Finland}

\author{Yuxiao Ding}
\affiliation{Department of Applied Physics, Aalto University, 02150 Espoo, Finland}

\author{Anshika Mishra}
\affiliation{Department of Applied Physics, Aalto University, 02150 Espoo, Finland}

\author{Javaria Arshad}
\affiliation{Department of Applied Physics, Aalto University, 02150 Espoo, Finland}

\author{Robert Drost}
\affiliation{Department of Applied Physics, Aalto University, 02150 Espoo, Finland}

\author{Shawulienu Kezilebieke}
\affiliation{University of Jyväskylä, Department of Chemistry, 
FI-40014 University of Jyväskylä, Finland}

\author{Peter Liljeroth}
\affiliation{Department of Applied Physics, Aalto University, 02150 Espoo, Finland}

\author{Adolfo O. Fumega}
\email{adolfo.oterofumega@aalto.fi}
\affiliation{Department of Applied Physics, Aalto University, 02150 Espoo, Finland}

\maketitle

\tableofcontents

\newpage

%-----------------------------------------------------------------------------------------------------------------
\section{Higher-order harmonics of a single lattice: Bragg peaks of the higher Brillouin zones}
\label{sec:bragg}

For a system made of a single primary lattice ($L=1$) there are no cross contributions, and the density of
Eq.~(5) of the main text reduces to the self terms, with weights $s_n=\beta^{n-1}/n!$,
\begin{equation}
\phi(\mathbf r)=\sum_{n=1}^{N} s_n\,[\phi_1(\mathbf r)]^n,\qquad
\phi_1(\mathbf r)=\frac{A}{2}\sum_{\mathbf g_1}e^{i\mathbf g_1\cdot\mathbf r},
\label{eq:single}
\end{equation}
where the sum runs over the first reciprocal shell (six vectors for a triangular lattice). Expanding the power,
\begin{equation}
[\phi_1(\mathbf r)]^n=\left(\frac{A}{2}\right)^{n}\sum_{\mathbf g_{1,1},\dots,\mathbf g_{1,n}}
e^{i(\mathbf g_{1,1}+\dots+\mathbf g_{1,n})\cdot\mathbf r}
=\left(\frac{A}{2}\right)^{n}\sum_{\mathbf G}P_n(\mathbf G)\,e^{i\mathbf G\cdot\mathbf r},
\end{equation}
where $P_n(\mathbf G)$ counts the ordered $n$-tuples of first-shell vectors that add up to the reciprocal-lattice
vector $\mathbf G$. The $n$-th order term therefore contains every Bragg peak $\mathbf G$ that can be reached with
at most $n$ first-shell steps, and the Fourier coefficient of each peak is
\begin{equation}
c_{\mathbf G}=\sum_{n\ge n_{\min}(\mathbf G)}s_n\left(\frac{A}{2}\right)^{n}P_n(\mathbf G),
\label{eq:bragg_coefficient}
\end{equation}
dominated by its lowest order $n_{\min}(\mathbf G)$ whenever $s_n(A/2)^n$ decreases with $n$. The self harmonics
of the plane-wave model thus generate, without any additional parameter, the reciprocal-lattice vectors beyond the
first shell, i.e.\ the Bragg peaks of the higher Brillouin zones that appear in the Fourier transform of any STM
image whose corrugation is not purely sinusoidal.

\begin{figure*}[ht!]
    \centering
    \includegraphics[width=\textwidth]{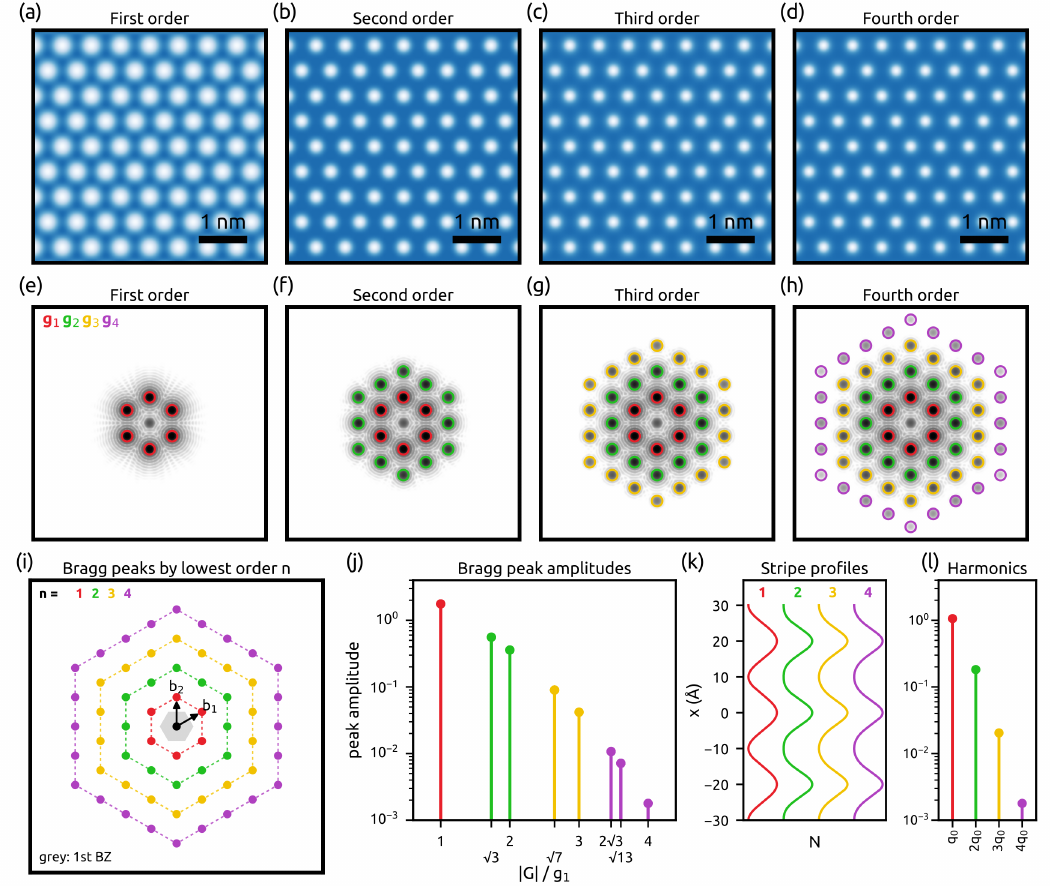}
    \caption{\textbf{Higher-order self harmonics of a single triangular lattice and the Bragg peaks of the higher
    Brillouin zones.} Lattice I of Fig.~1 of the main text ($a=6$~\AA, $A=1$, $s_n=\beta^{n-1}/n!$ with $\beta=0.7$, no
    vacuum decay). (a)--(d) Real-space density including the orders up to $N=1,2,3,4$
    ($4.8\times4.8$~nm$^2$). (e)--(h) Corresponding FFTs (logarithmic grey scale, same range below the
    first-order peak in every panel); circles mark the Bragg peaks coloured by the lowest order that produces them
    ($\mathbf g_1$ red, $\mathbf g_2$ green, $\mathbf g_3$ yellow, $\mathbf g_4$ purple, colour code of Fig.~1).
    (i) Reciprocal lattice coloured by that order: the peaks of order $n$ lie on the $n$-th hexagonal ring (dashed);
    first Brillouin zone in grey. (j) Amplitude of the Bragg peaks for $N=4$ (real-space amplitude $2|c_\mathbf{G}|$
    of each cosine) versus $|\mathbf G|/g_1$. (k) Profiles across a stripe of period 20~\AA\ including the orders up
    to $N=1$--4 (normalized, offset) and (l) amplitudes of its harmonics $m\mathbf q_0$ for $N=4$. Computed with
    \emph{mylattice} (exact harmonic spectrum).}
    \label{fig:bragg}
\end{figure*}

For the triangular lattice, writing $\mathbf G=h\mathbf b_1+k\mathbf b_2$ with $\mathbf b_1$ and $\mathbf b_2$ at
$60^\circ$, $n_{\min}=|h|+|k|$ if $hk\ge 0$ and $\max(|h|,|k|)$ otherwise, and
$|\mathbf G|^2=g_1^2(h^2+hk+k^2)$. The Bragg peaks of order $n$ lie on the $n$-th hexagonal ring of the reciprocal
lattice, which contains $6n$ peaks (Fig.~\ref{fig:bragg}i): the second order adds the shells
$|\mathbf G|=\sqrt3\,g_1$ and $2g_1$, the third order $\sqrt7\,g_1$ and $3g_1$, and the fourth order
$2\sqrt3\,g_1$, $\sqrt{13}\,g_1$ and $4g_1$. The order is not monotonic in $|\mathbf G|$: the $2\sqrt3\,g_1$ shell
($n=4$) lies inside the $3g_1$ one ($n=3$). Within one order, shells reached in more ways are stronger: at
$n=2$, $P_2=2$ for the $\sqrt3$ shell ($\mathbf g_a+\mathbf g_b$ and $\mathbf g_b+\mathbf g_a$) and $P_2=1$ for
the $2g_1$ shell ($\mathbf g_a+\mathbf g_a$) (Fig.~\ref{fig:bragg}j). A basis $\mathcal B$ multiplies every
coefficient by its structure factor $\sum_{\boldsymbol\tau}e^{-i\mathbf G\cdot\boldsymbol\tau}$ and can extinguish
particular shells.

Figure~\ref{fig:bragg} shows the triangular lattice of Fig.~1 of the main text (lattice I, $a=6$~\AA, $A=1$) with
the weights of Eq.~(5) of the main text, $s_n=\beta^{n-1}/n!$ with $\beta=0.7$
($s_n=1,\,0.35,\,0.082,\,0.014$ for $n=1$--$4$; for a single lattice $\gamma$ plays no role). In real space (Fig.~\ref{fig:bragg}a--d) the higher orders only
sharpen the maxima; in the FFT (Fig.~\ref{fig:bragg}e--h) every new order adds a complete hexagonal ring of
Bragg peaks. The same holds for a stripe (or a one-dimensional CDW) $\phi_1=A\cos(\mathbf q_0\cdot\mathbf r)$: the
order $n$ contains the harmonics $m\mathbf q_0$ with $m\le n$ and $m\equiv n \pmod 2$, so the $m$-th harmonic first
appears at order $m$ and the profile becomes increasingly non-sinusoidal (Fig.~\ref{fig:bragg}kl).

\newpage
%-----------------------------------------------------------------------------------------------------------------
\section{Vacuum decay of the Fourier components}
\label{sec:decay}

In the Tersoff--Hamann approximation the tunnelling current at small bias is proportional to the local density of
states of the sample at the position of the tip~\cite{Tersoff1983,Tersoff1985}. Outside the surface each component
of a sample wave function with parallel wavevector $\mathbf k_\parallel$ decays into the vacuum as
$\exp(-\sqrt{\kappa^2+k_\parallel^2}\,z)$, with $\kappa=\sqrt{2m_e\varphi}/\hbar$ set by the barrier height $\varphi$; numerically
$\kappa=0.512\sqrt{\varphi[\mathrm{eV}]}$~\AA$^{-1}$, where $0.512$~\AA$^{-1}=\sqrt{2m_e\cdot1\,\mathrm{eV}}/\hbar$.
For all the systems of this work, we take $\varphi=4.5$~eV, a typical work function, i.e.\ $\kappa=1.087$~\AA$^{-1}$. A component of the density with
wavevector $\mathbf q$ comes from products of two such waves whose parallel wavevectors differ by $\mathbf q$, the
slowest decay being that of $\mathbf k_\parallel=\pm\mathbf q/2$, i.e.\
$\exp(-2\sqrt{\kappa^2+q^2/4}\,z)=\exp(-\sqrt{4\kappa^2+q^2}\,z)$. Relative to the uniform component, which decays
as $\exp(-2\kappa z)$, the corrugation with wavevector $\mathbf q$ is attenuated by
\begin{equation}
D(q)=\exp\!\left[-z\left(\sqrt{4\kappa^2+q^2}-2\kappa\right)\right]
=\exp\!\left[-\frac{z\,q^2}{\sqrt{4\kappa^2+q^2}+2\kappa}\right],
\label{eq:decay}
\end{equation}
which for $q\ll\kappa$ reduces to the familiar $\exp(-zq^2/4\kappa)$ of Tersoff and Hamann~\cite{Tersoff1985,Chen2008}.
Here $z$ is an effective tip--sample distance, and $D(0)=1$.

The essential point is that $D$ must be applied to the Fourier components of the final density, at the true
wavevector $\mathbf q=\sum_p\mathbf g_{1,p}$ of every harmonic. Multiplying instead each primary field
$\phi_\ell$ by $D(|\mathbf g_1|)$ would damp an order-$n$ product by $\prod_pD(|\mathbf g_{1,p}|)$ rather than
$D(|\sum_p\mathbf g_{1,p}|)$; and a filter on the FFT grid would damp the aliased harmonics at the wrong
$|\mathbf q|$. \emph{mylattice} therefore enumerates the exact sparse spectrum of Eq.~(5) of the main text (integer
indices of every harmonic, its order and the lattices involved), multiplies each coefficient by $D(|\mathbf q|)$ and
synthesizes the image from it. A direct consequence is that moir\'e components, which have small $|\mathbf q|$ but
are built from large primary wavevectors, survive the vacuum decay much better than the atomic lattices. For the
bilayer of Fig.~1 at $z=3$~\AA, $D=0.39$ and $0.27$ for the first shells of lattices I and II, but $0.89$ for the
moir\'e wavevector ($|\mathbf q|=0.42$~\AA$^{-1}$, period 14.9~\AA).

\begin{figure*}[ht!]
    \centering
    \includegraphics[width=\textwidth]{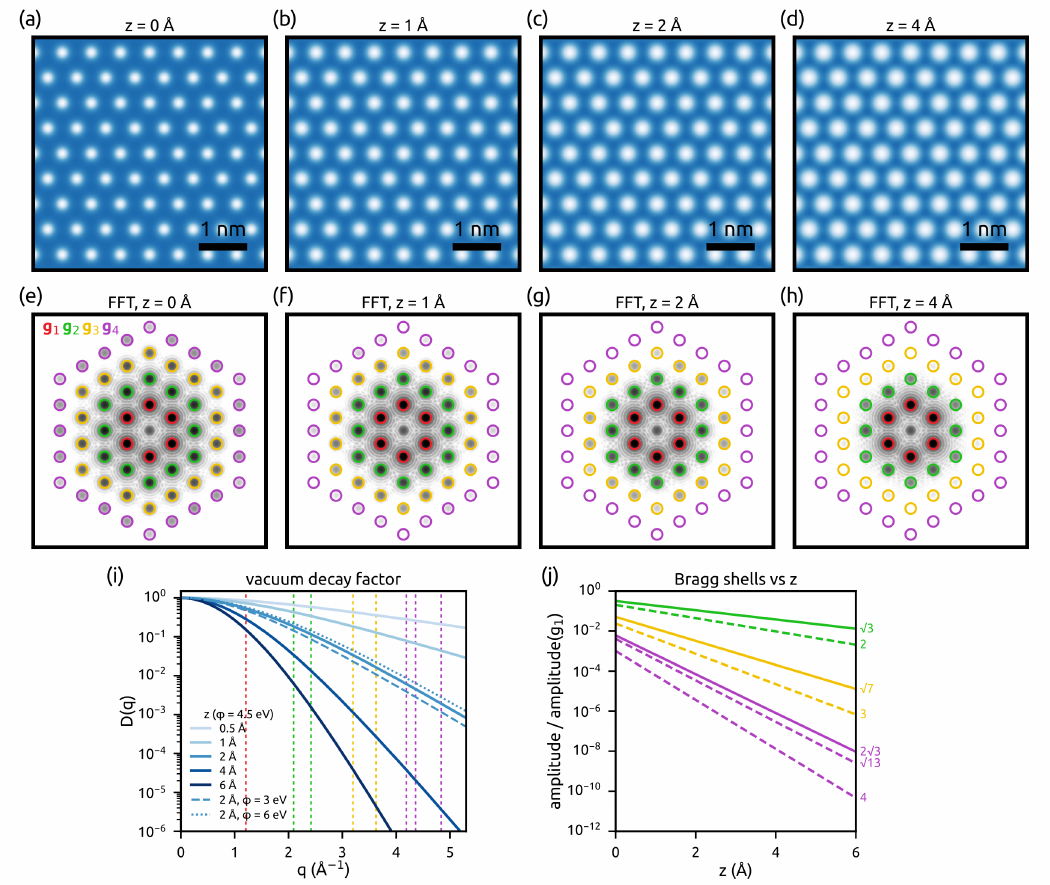}
    \caption{\textbf{Vacuum decay of the harmonics.} Triangular lattice of Fig.~\ref{fig:bragg} with the orders up
    to $N=4$, and every Fourier component multiplied by the vacuum decay factor $D(|\mathbf q|)$ of
    Eq.~(\ref{eq:decay}) ($\varphi=4.5$~eV). (a)--(d) Real-space density for $z=0$, 1, 2 and 4~\AA. (e)--(h)
    Corresponding FFTs (same grey scale relative to the first-order peak as in Fig.~\ref{fig:bragg}); all Bragg
    peaks up to the fourth order are circled, also those that have faded. (i) $D(q)$ for several $z$ at
    $\varphi=4.5$~eV (solid) and for $z=2$~\AA\ at $\varphi=3$ and 6~eV (dashed, dotted); the vertical dashed lines
    mark the Bragg shells, coloured by order. (j) Amplitude of every Bragg shell relative to the first one versus
    $z$ (solid and dashed lines distinguish the shells of the same order, labelled by $|\mathbf G|/g_1$).}
    \label{fig:decay}
\end{figure*}

Figure~\ref{fig:decay} shows the effect on the single triangular lattice of Sec.~\ref{sec:bragg} including the
orders up to four. As $z$ grows, the high-order Bragg peaks fade from the FFT, starting from the outermost rings
(Fig.~\ref{fig:decay}e--h), and the real-space maxima broaden towards the first-order image
(Fig.~\ref{fig:decay}a--d). Since the images are normalized, only the ratios between peaks are observable; the
ratio of a shell $\mathbf G$ to the first one decays exponentially,
\begin{equation}
\frac{|c_{\mathbf G}(z)|}{|c_{\mathbf g_1}(z)|}=\frac{|c_{\mathbf G}(0)|}{|c_{\mathbf g_1}(0)|}
\exp\!\left[-z\left(\sqrt{4\kappa^2+G^2}-\sqrt{4\kappa^2+g_1^2}\right)\right],
\end{equation}
faster for larger $|\mathbf G|$ [straight lines in Fig.~\ref{fig:decay}j. Images taken at several tip heights
(setpoints) would thus determine both $z$ and $\kappa$. From a single image only their combination is constrained (to leading order $z/\kappa$), so the inferred $z$ is an
effective distance for the assumed $\kappa$: a barrier of 4 or 5.5~eV instead of 4.5~eV changes the best-matching
$z$ by about $-5\%$ or $+9\%$, while $D(q)$ remains the same within $4\times10^{-3}$ up to $q=3$~\AA$^{-1}$.

\newpage
%-----------------------------------------------------------------------------------------------------------------

\section{Experimental STM artifacts}
\label{sec:artifacts}

\begin{figure*}[ht!]
    \centering
    \includegraphics[width=0.92\textwidth]{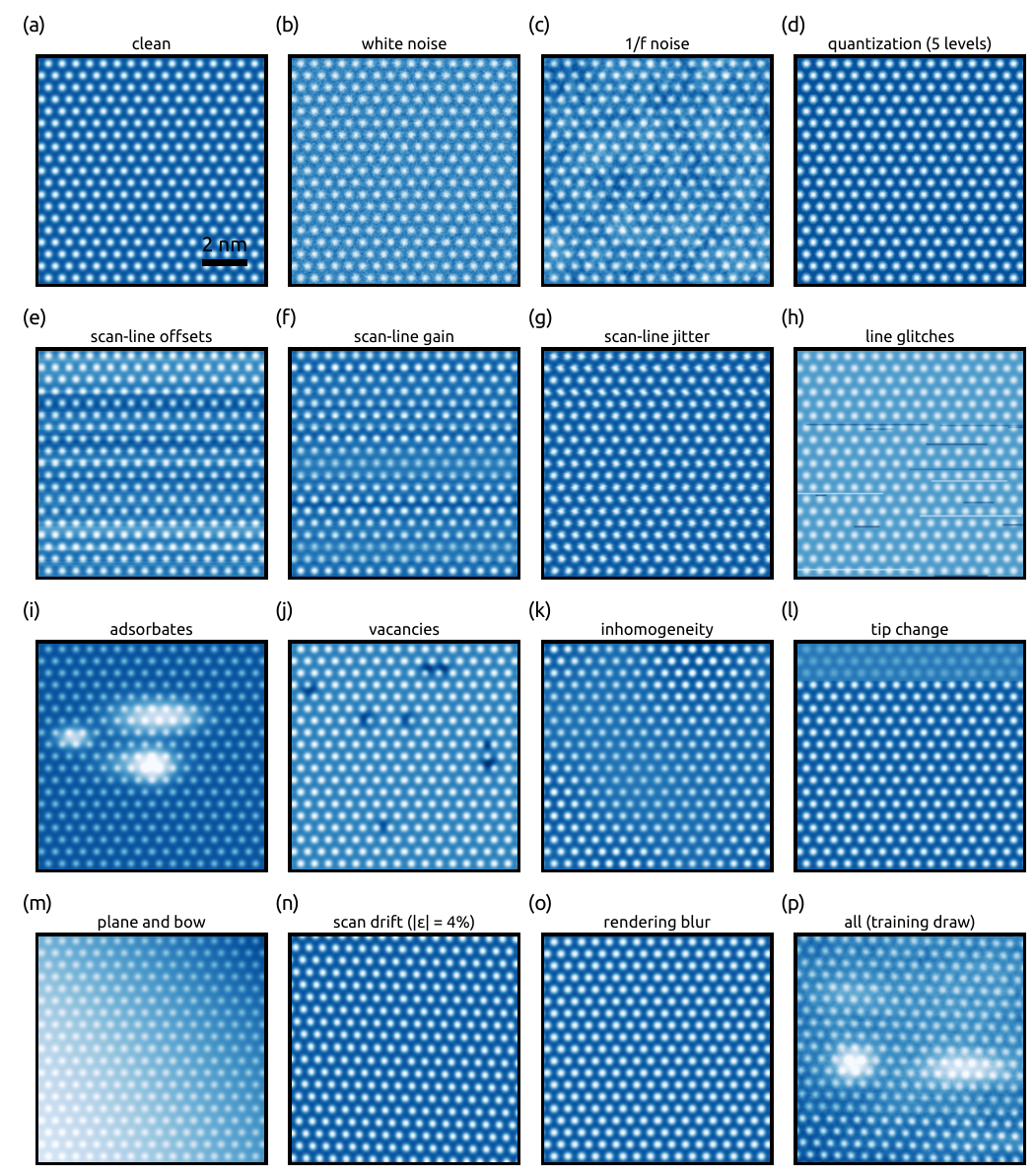}
    \caption{\textbf{STM artifacts in real space.} (a) Clean image of a triangular lattice ($a=6$~\AA, orders up to
    3, $s_n=\beta^{n-1}/n!$ with $\beta=0.7$, $z=1$~\AA; $10\times10$~nm$^2$, $256\times256$~px as the training images of the
    network of Fig.~1). (b)--(o) The same image with one artifact at a time, applied with the artifact model of
    \emph{mylattice} at the upper end of its training range (Table~\ref{tab:artifacts}); panels (d), (f), (l) and (o) are exaggerated beyond the training range for visibility (quantization with 5 levels, line gain 0.25,
    tip change with gain 0.5 and blur 1~\AA, blur 1.2~px). (n) Scan drift with
    $(\epsilon_1,\epsilon_2)=(0.035,0.019)$. (p) All artifacts with the distributions of the training (one random
    draw). Fast scan axis along $x$; colour scale of each panel between its 0.5 and 99.5 percentiles, as in an STM
    display. The FFTs are shown in Fig.~\ref{fig:artifacts_fft}.}
    \label{fig:artifacts_real}
\end{figure*}

\begin{figure*}[ht!]
    \centering
    \includegraphics[width=0.92\textwidth]{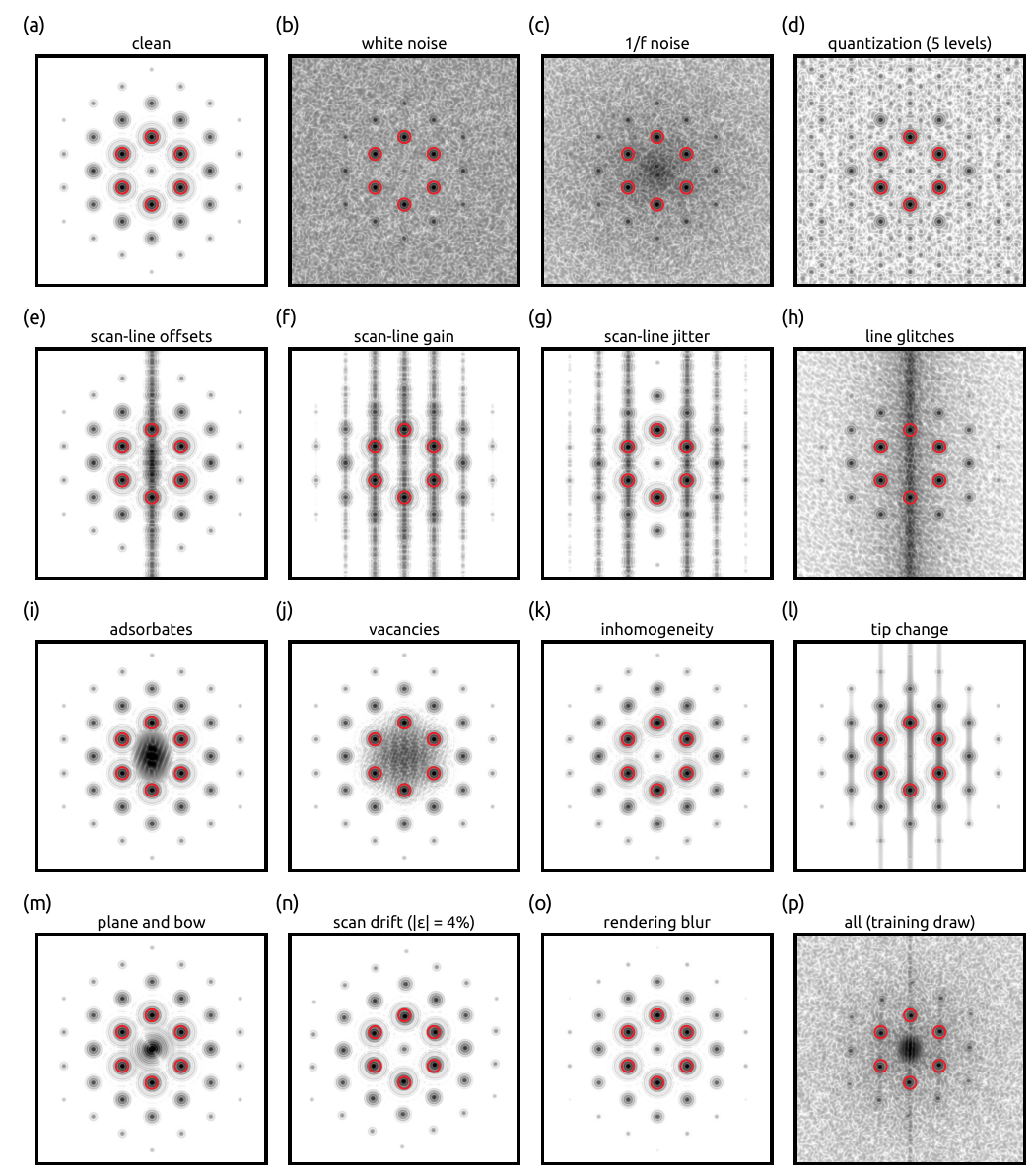}
    \caption{\textbf{STM artifacts in Fourier space.} FFTs of the images of Fig.~\ref{fig:artifacts_real}, with the
    same logarithmic grey scale in all panels; red circles mark the first-order Bragg peaks of the undistorted
    lattice. Scan-line artifacts (e)--(h), (l) produce streaks along $k_y$; noise (b), (c) and surface artifacts (i),
    (j) add diffuse intensity; the scan drift (n) deforms the hexagons of Bragg peaks.}
    \label{fig:artifacts_fft}
\end{figure*}

Real STM images differ from the model of Eq.~(5) not only through noise but through a number of instrumental and
surface artifacts~\cite{Chen2008,Voigtlander2015,Klapetek2018}, which shift, broaden or streak the Fourier peaks and
add intensity that belongs to no lattice. 
To make the networks of the main text applicable to measured images, every
synthetic training image is corrupted by a random combination of these artifacts, drawn independently for each
image. Randomizing the imperfections of the simulation in this way, so that a measured image appears to the network
as one more variation, is known as domain randomization~\cite{Tobin2017}; physical simulations with noise and
scanning artifacts have also been used to train networks that denoise STM images~\cite{Joucken2022}. The artifacts
are listed in Table~\ref{tab:artifacts}, together with their physical origin, how they are modelled and their range
in the training of the network for the system of Fig.~1 of the main text, and they are illustrated one by one on the
triangular lattice in Figs.~\ref{fig:artifacts_real} (real space) and~\ref{fig:artifacts_fft} (FFT). All
amplitudes are in units of the standard deviation of the clean image, which is standardized before the artifacts
are applied; during the first $8\times10^3$ training steps their strength is ramped from 0.3 to 1, so that the
network first learns from nearly clean images \cite{Bengio2009}.

\paragraph*{Noise.} Electronic (preamplifier, shot) noise is white and spreads uniformly over the FFT
(Figs.~\ref{fig:artifacts_real}b,~\ref{fig:artifacts_fft}b); it is optionally low-pass filtered to account
for the bandwidth of the feedback loop and for resampled images. Mechanical vibrations, thermal drift of the gap and
tip instabilities give $1/f^\nu$ noise~\cite{Chen2008,Voigtlander2015}, whose power grows towards $k=0$ and which
appears in real space as a slowly varying background (Figs.~\ref{fig:artifacts_real}c,~\ref{fig:artifacts_fft}c).
Images exported as 8-bit renderings are quantized between clipped intensity limits
(Figs.~\ref{fig:artifacts_real}d,~\ref{fig:artifacts_fft}d, exaggerated).

\paragraph*{Scan-line artifacts.} Because an image is recorded line by line, the most common
artifacts~\cite{Klapetek2018,Necas2012} are correlated along the slow scan axis and uncorrelated between lines:
offsets of the whole line (settling of the $z$ feedback, small tip changes), fluctuations of the line contrast,
lateral shifts of the lines along the fast axis (piezo noise and hysteresis between the trace and retrace) and short
glitches where the tip briefly picks up or loses something. All of them concentrate their spectral weight on lines
along $k_{\mathrm{slow}}$ ($k_y$ for a fast axis along $x$): offsets and glitches through $k_x=0$
(Figs.~\ref{fig:artifacts_real}e,h,~\ref{fig:artifacts_fft}e,h), contrast fluctuations through every Bragg peak
(Figs.~\ref{fig:artifacts_real}f,~\ref{fig:artifacts_fft}f) and lateral jitter through every Bragg peak with
$k_x\ne0$, increasingly with $k_x$ (Figs.~\ref{fig:artifacts_real}g,~\ref{fig:artifacts_fft}g). A sudden tip
change, a frequent event that limits unattended STM operation~\cite{Rashidi2018,Krull2020}, changes the contrast
and the sharpness of the image from a given line on (Figs.~\ref{fig:artifacts_real}l,~\ref{fig:artifacts_fft}l,
exaggerated).

\paragraph*{Surface.} Adsorbates and vacancies appear as bright and dark blobs, often dragged along the fast axis
by the tip (Figs.~\ref{fig:artifacts_real}i,j,~\ref{fig:artifacts_fft}i,j); their spectral weight is diffuse and
mostly at small $k$. A smooth multiplicative modulation of the contrast (spatial variations of the density of
states, strain, subsurface defects) broadens the Bragg peaks (Figs.~\ref{fig:artifacts_real}k,~\ref{fig:artifacts_fft}k).
Sample tilt and the bow of tube scanners add a plane and a parabola
(Figs.~\ref{fig:artifacts_real}m,~\ref{fig:artifacts_fft}m), which are removed by the levelling of the
preprocessing~\cite{Klapetek2018}.

\paragraph*{Scanner distortions.} Thermal drift and piezo creep during the scan, together with calibration errors
of the two scan axes, deform the image~\cite{Yurov1994,Croft2001}. To first order, this is an affine map
$\mathbf r_{\rm sample}=M\mathbf r_{\rm image}$; its rotation and isotropic scale cannot be distinguished from the
orientation and lattice constant of the lattices, so we keep the traceless symmetric part,
$M=\begin{pmatrix}1+\epsilon_1&\epsilon_2\\ \epsilon_2&1-\epsilon_1\end{pmatrix}$.
It is applied exactly in the synthesis, by evaluating every harmonic at the apparent wavevector
$\mathbf q_{\rm app}=M^{T}\mathbf q$: the hexagons of Bragg peaks become ellipses, and every peak is shifted
proportionally to $|\mathbf q|$ (Figs.~\ref{fig:artifacts_real}n,~\ref{fig:artifacts_fft}n; circles: undistorted
first-order positions). This is the distortion that drift-correction procedures remove from measured
images~\cite{Yurov1994,Lawler2010}; the networks predict $(\epsilon_1,\epsilon_2)$ together with the model
parameters. Finally, a weak Gaussian blur accounts for the interpolation of rendered or resampled images
(Figs.~\ref{fig:artifacts_real}o,~\ref{fig:artifacts_fft}o, exaggerated); like the vacuum decay, it damps the
high-order harmonics.

Figures~\ref{fig:artifacts_real}p,~\ref{fig:artifacts_fft}p show one random draw of all artifacts with the
distributions of Table~\ref{tab:artifacts}, i.e.\ a typical training image.
Nonlinear piezo creep and hysteresis, double or multiple tips (ghost images), atomic steps, domain boundaries and
spatial variations of the moir\'e twist~\cite{Uri2020} are not included either; the latter broaden the moir\'e peaks.

\paragraph*{Preprocessing.} Synthetic and experimental images go through the same preprocessing before entering the
network: subtraction of a robust plane, median levelling of every scan line along the fast axis, robust
standardization (median and median absolute deviation) and clipping at $\pm5$ standard deviations, as commonly done
in STM analysis software~\cite{Necas2012,Horcas2007}. The Fourier channel is the logarithm of the modulus of the
FFT of the image multiplied by a circular Tukey window~\cite{Harris1978} ($\alpha=0.3$), restricted to
$0.1\le|\mathbf k|\le4.5$~\AA$^{-1}$.

\newpage

\begin{table*}[ht!]
\caption{\textbf{STM artifacts of the synthetic training images.} Ranges of the network of the Fig.~1 system (main
text). $I$: image, with the clean image standardized to unit standard deviation (the unit of all amplitudes);
$X,Y\in[-1,1]$: coordinates across the image; $j$: scan line (fast axis along $x$); $\xi$: white Gaussian noise of
unit variance; $u_j$: unit-variance first-order autoregressive sequence over the lines,
$u_j=\rho\,u_{j-1}+\sqrt{1-\rho^2}\,\varepsilon_j$ ($\varepsilon_j$ white), independent for every artifact;
$G_\sigma\ast$: Gaussian blur of width $\sigma$; $p$: probability that an image contains the artifact. Parameters are
drawn uniformly (log-uniformly for $\sigma_w$) for every image. The artifacts are applied from the surface to the
rendering: inhomogeneity, adsorbates, vacancies, tip change, plane and bow, $1/f^\nu$ noise, scan lines, white
noise, blur, quantization; the drift acts in the synthesis.}
\label{tab:artifacts}
\footnotesize
\begin{tabular}{lllll}
\hline\hline
\parbox[t]{2.2cm}{\raggedright Artifact} & \parbox[t]{3.3cm}{\raggedright Origin} & \parbox[t]{4.0cm}{\raggedright Model} & \parbox[t]{3.0cm}{\raggedright Training range} & \parbox[t]{2.9cm}{\raggedright FFT signature} \\[1pt]
\hline
\parbox[t]{2.2cm}{\raggedright White noise} & \parbox[t]{3.3cm}{\raggedright electronics, shot noise} & \parbox[t]{4.0cm}{\raggedright $I+\sigma_w\,\xi$ ($\xi$ optionally low-pass filtered)} & \parbox[t]{3.0cm}{\raggedright $\sigma_w$ 0.02--0.8; filter 0--1~px} & \parbox[t]{2.9cm}{\raggedright flat background} \\[1pt]
\parbox[t]{2.2cm}{\raggedright $1/f^\nu$ noise} & \parbox[t]{3.3cm}{\raggedright vibrations, gap drift, tip instabilities} & \parbox[t]{4.0cm}{\raggedright $I+\sigma_f\,\eta$, power of $\eta\propto|\mathbf k|^{-\nu}$} & \parbox[t]{3.0cm}{\raggedright $\sigma_f$ 0.01--0.4, $\nu$ 1--2.5, $p=0.6$} & \parbox[t]{2.9cm}{\raggedright background rising to $k=0$} \\[1pt]
\parbox[t]{2.2cm}{\raggedright Quantization} & \parbox[t]{3.3cm}{\raggedright 8-bit rendered images} & \parbox[t]{4.0cm}{\raggedright 256 levels between the quantiles $c$ and $1-c$} & \parbox[t]{3.0cm}{\raggedright $c$ 0--1\%, $p=0.3$} & \parbox[t]{2.9cm}{\raggedright weak floor} \\[1pt]
\parbox[t]{2.2cm}{\raggedright Line offsets} & \parbox[t]{3.3cm}{\raggedright $z$-feedback settling, small tip changes} & \parbox[t]{4.0cm}{\raggedright $I+\sigma_o\,u_j$} & \parbox[t]{3.0cm}{\raggedright $\sigma_o$ 0--0.4, $\rho$ 0--0.95, $p=0.8$} & \parbox[t]{2.9cm}{\raggedright streak along $k_y$ at $k_x=0$} \\[1pt]
\parbox[t]{2.2cm}{\raggedright Line gain} & \parbox[t]{3.3cm}{\raggedright contrast fluctuations} & \parbox[t]{4.0cm}{\raggedright $(1+\sigma_g\,u_j)\,I$} & \parbox[t]{3.0cm}{\raggedright $\sigma_g$ 0--0.1, $\rho$ 0--0.9, $p=0.3$} & \parbox[t]{2.9cm}{\raggedright streaks along $k_y$ through all peaks} \\[1pt]
\parbox[t]{2.2cm}{\raggedright Line jitter} & \parbox[t]{3.3cm}{\raggedright piezo noise, hysteresis} & \parbox[t]{4.0cm}{\raggedright $I(x-\sigma_s u_j,\,y_j)$} & \parbox[t]{3.0cm}{\raggedright $\sigma_s$ 0--0.5~px, $\rho$ 0--0.9, $p=0.5$} & \parbox[t]{2.9cm}{\raggedright streaks along $k_y$, growing with $|k_x|$} \\[1pt]
\parbox[t]{2.2cm}{\raggedright Line glitches} & \parbox[t]{3.3cm}{\raggedright tip pick-up and loss} & \parbox[t]{4.0cm}{\raggedright $I\pm h$ on segments of lines} & \parbox[t]{3.0cm}{\raggedright 1--20, length 5--150~px, $h$ 1--6, $p=0.3$} & \parbox[t]{2.9cm}{\raggedright streak along $k_y$} \\[1pt]
\parbox[t]{2.2cm}{\raggedright Tip change} & \parbox[t]{3.3cm}{\raggedright change of the tip apex} & \parbox[t]{4.0cm}{\raggedright $g\,G_{b}\ast I$ from a random line on} & \parbox[t]{3.0cm}{\raggedright $g$ 0.7--1.3, $b$ 0--0.6~\AA, $p=0.1$} & \parbox[t]{2.9cm}{\raggedright weaker high orders, streaks} \\[1pt]
\parbox[t]{2.2cm}{\raggedright Adsorbates} & \parbox[t]{3.3cm}{\raggedright molecules, clusters} & \parbox[t]{4.0cm}{\raggedright $I+\sum_m h_m\,g_m$, $g_m$ Gaussians of width $r_m$ ($e_m r_m$ along $x$)} & \parbox[t]{3.0cm}{\raggedright 0--6, $r_m$ 1.5--6~\AA, $h_m$ $-2$--6, $e_m$ 1--3, $p=0.5$} & \parbox[t]{2.9cm}{\raggedright diffuse, small $k$} \\[1pt]
\parbox[t]{2.2cm}{\raggedright Vacancies} & \parbox[t]{3.3cm}{\raggedright point defects} & \parbox[t]{4.0cm}{\raggedright as adsorbates, $h_m=-d_m$, $e_m=1$} & \parbox[t]{3.0cm}{\raggedright 0--8, $r_m$ 1--2.5~\AA, $d_m$ 0.5--2, $p=0.3$} & \parbox[t]{2.9cm}{\raggedright diffuse} \\[1pt]
\parbox[t]{2.2cm}{\raggedright Inhomogeneity} & \parbox[t]{3.3cm}{\raggedright LDOS variations, strain} & \parbox[t]{4.0cm}{\raggedright $(1+\mu\,\chi)\,I$, $\chi$ smooth random field} & \parbox[t]{3.0cm}{\raggedright $\mu$ 0--0.25, $p=0.4$} & \parbox[t]{2.9cm}{\raggedright broadened peaks} \\[1pt]
\parbox[t]{2.2cm}{\raggedright Plane and bow} & \parbox[t]{3.3cm}{\raggedright sample tilt, scanner bow} & \parbox[t]{4.0cm}{\raggedright $I+t_xX+t_yY+b_xX^2+b_yY^2$} & \parbox[t]{3.0cm}{\raggedright $|t_{x,y}|\le3$, $|b_{x,y}|\le1$} & \parbox[t]{2.9cm}{\raggedright small $k$ (removed)} \\[1pt]
\parbox[t]{2.2cm}{\raggedright Scan drift} & \parbox[t]{3.3cm}{\raggedright thermal drift, creep, calibration} & \parbox[t]{4.0cm}{\raggedright $\mathbf q\to M^{T}\mathbf q$ in the synthesis} & \parbox[t]{3.0cm}{\raggedright $|\boldsymbol\epsilon|\le0.04$} & \parbox[t]{2.9cm}{\raggedright elliptic hexagons, shifted peaks} \\[1pt]
\parbox[t]{2.2cm}{\raggedright Rendering blur} & \parbox[t]{3.3cm}{\raggedright interpolation, resampling} & \parbox[t]{4.0cm}{\raggedright $G_{\sigma_r}\ast I$} & \parbox[t]{3.0cm}{\raggedright $\sigma_r$ 0--0.5~px, $p=0.3$} & \parbox[t]{2.9cm}{\raggedright damped high orders} \\[3pt]
\hline\hline
\end{tabular}
\end{table*}

\newpage

\newpage

%-----------------------------------------------------------------------------------------------------------------
\section{Neural-network inference plus refinement}
\label{sec:protocol}

\paragraph*{Neural network.} Every system of the main text has its own network, trained once over wide priors of its
parameters (lattice constants within $\pm5$--15\%, arbitrary orientations, amplitudes, $\beta$ and $\gamma$ over one
to three decades) with the STM artifacts of Section~\ref{sec:artifacts}, on the field of view and pixel size of its measurement. For
a measured image it gives all parameters with their uncertainties within seconds, without any starting point.

\paragraph*{Refinement.} The network estimate is refined against the image by gradient descent with the forward
model of the network, on the training grid and after the same preprocessing. 
The refinement minimizes the sum of two misfits between simulation and image. The first compares their power
spectra on a logarithmic scale, within the region of the Fourier plane seen by the network, so that weak high-order
peaks count as much as the strong primary ones; since the model contains no noise, a smooth background, estimated
once from the measured spectrum by removing its peaks with a wide median filter, is added to the simulated
spectrum, so that the fit matches the peaks rather than the noise floor. The power spectrum does not depend on the
positions of the lattices; these are fixed by the second misfit, which compares the images in real space: at every
step the simulation is scaled and offset to the image by linear least squares, since the contrast and offset of a
measured image are arbitrary, and the residual enters through a Huber loss, quadratic for small residuals and
linear for large ones, so that adsorbates, glitches and other features absent from the model do not dominate the fit.
The refinement proceeds in stages, as a human would: geometry (lattice constants,
angles and scan drift) on a smoothed power spectrum, then amplitudes, $\beta$, $\gamma$ and $z$, then the registry in
real space (initialized from the Fourier phases of the image), and finally all parameters together, followed by a
quasi-Newton polish.
% The network posterior enters as a Gaussian prior on the amplitude-type parameters ($A_\ell$,
% $\beta$, $\gamma$, $z$), which keeps the fit from drifting along directions that the image does not constrain; it is weighted by a factor of 100 against the per-pixel likelihood, i.e.\ as if the image contained one independent
% datum per 100 pixels, consistent with the calibration factors below, which measure the same correlation of the residuals; the
% geometry has no prior. The prior is not used for a parameter whose network 68\% interval extends beyond the training
% range: the network posterior is then truncated, a sign that the image differs from the synthetic ones (for the TaSe$_2$ map, $\beta$ and $z$), and that parameter is determined by the image alone. 
Moir\'e twins, i.e.\ geometries
of a lattice seen mostly through its cross terms that produce the same moir\'e wavevectors, are built from the
refined estimate and refined briefly. The misfit of a candidate is the larger of its unexplained real-space variance
$1-r^2$ and of $1-r_{\rm FFT}$, with $r$ and $r_{\rm FFT}$ the correlations of the real-space images and of the
logarithmic power spectra, each relative to the best candidate: the real space is sensitive to the registry of the
moir\'e pattern, the power spectrum to the positions of weak Bragg peaks, which distinguish twins that give the same
moir\'e harmonics. Candidates within 5\% of the smallest misfit, a tolerance set on synthetic test images, are considered equivalent, and among them the one most
compatible with the priors is kept, the network estimate being preferred otherwise. The whole procedure takes 1--3~min per image on four CPU cores.

\begin{figure*}[ht!]
    \centering
    \includegraphics[width=\textwidth]{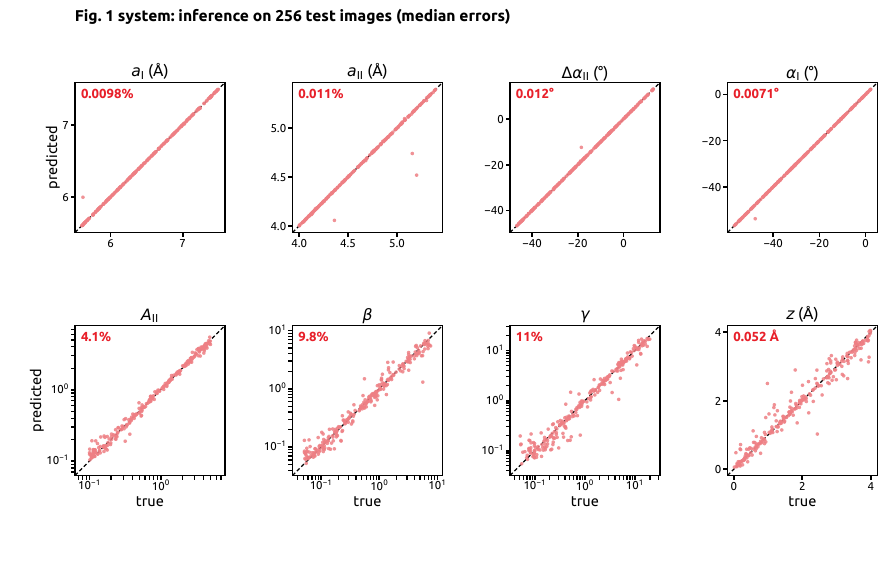}
    \caption{\textbf{Accuracy of the inference: the system of Fig.~1.} Predicted versus true values of every parameter
    on 256 synthetic test images over the priors of the network, with the STM artifacts of the training; numbers:
    median errors.}
    \label{fig:inf_fig1}
\end{figure*}

\begin{figure*}[h!]
    \centering
    \includegraphics[width=\textwidth]{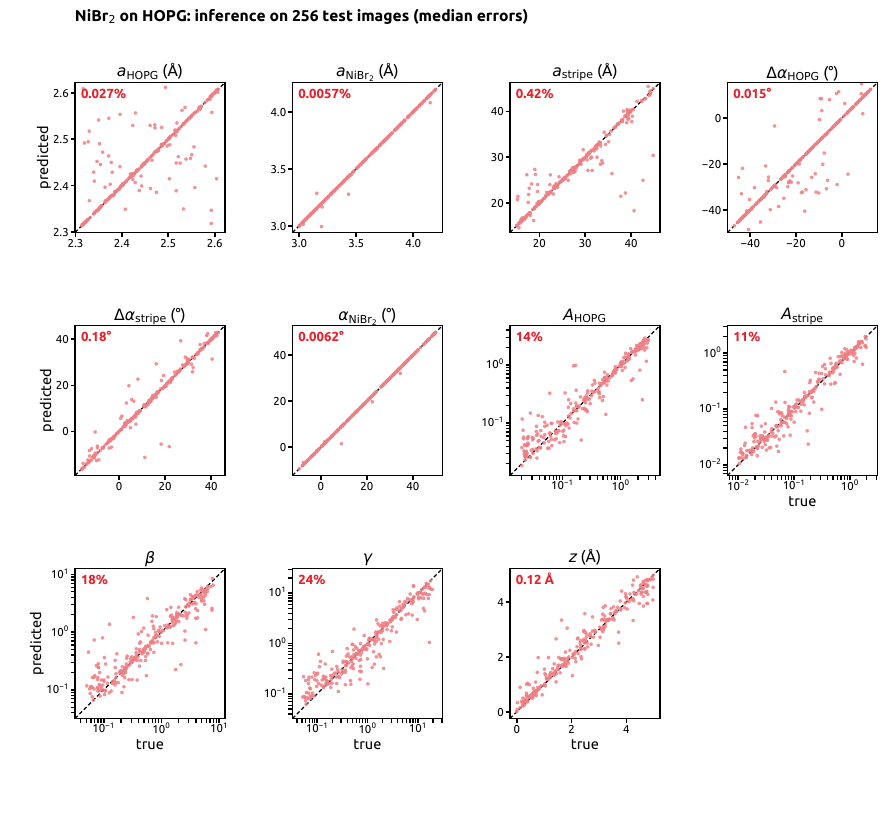}
    \caption{\textbf{Accuracy of the inference: NiBr$_2$/HOPG.} Predicted versus true values of every parameter
    on 256 synthetic test images over the priors of the network, with the STM artifacts of the training; numbers:
    median errors.}
    \label{fig:inf_nibr2}
\end{figure*}

\begin{figure*}[h!]
    \centering
    \includegraphics[width=\textwidth]{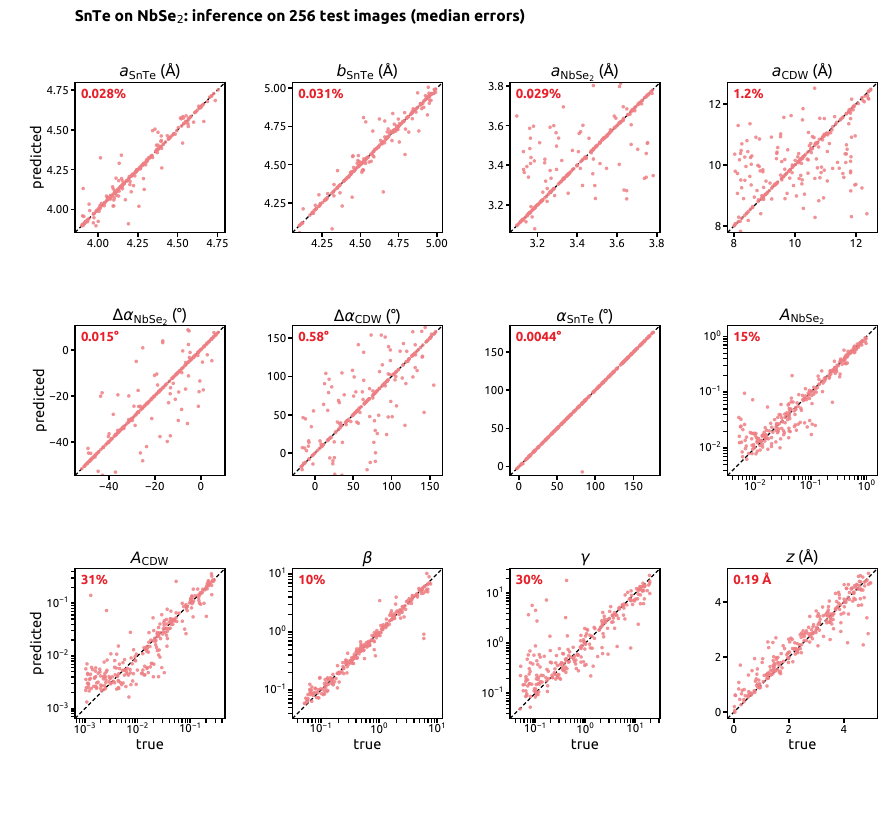}
    \caption{\textbf{Accuracy of the inference: SnTe/NbSe$_2$.} Predicted versus true values of every parameter
    on 256 synthetic test images over the priors of the network, with the STM artifacts of the training; numbers:
    median errors.}
    \label{fig:inf_snte}
\end{figure*}

\begin{figure*}[h!]
    \centering
    \includegraphics[width=\textwidth]{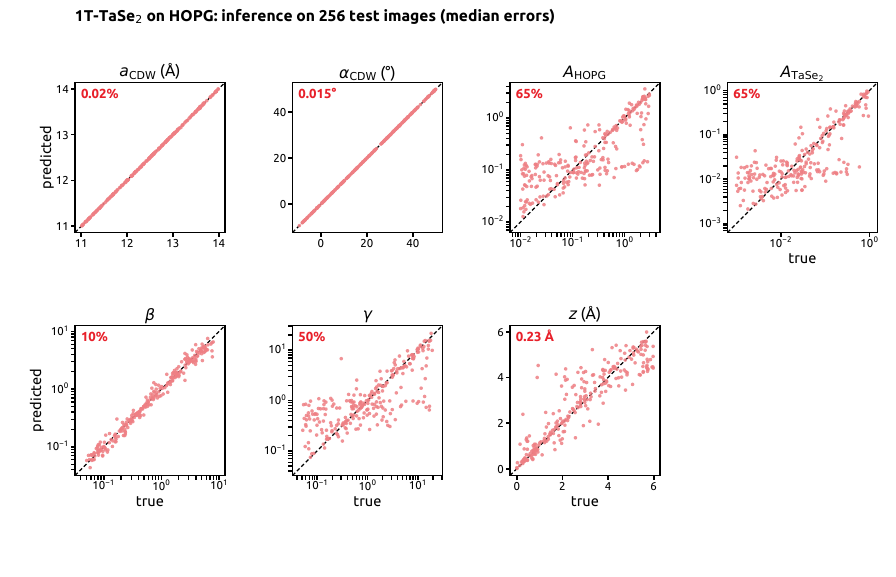}
    \caption{\textbf{Accuracy of the inference: TaSe$_2$/HOPG.} Predicted versus true values of every parameter
    on 256 synthetic test images over the priors of the network, with the STM artifacts of the training; numbers:
    median errors.}
    \label{fig:inf_tase2}
\end{figure*}

\paragraph*{Accuracy.} How close the inferred parameters are to the true ones can only be measured on images whose
parameters are known. We therefore run the inference, with the same steps as for a measured image, on 256 synthetic
test images per system, drawn from the priors of its network and with all the STM artifacts of the training; their
number is a compromise between the computing time (1--3~min per image) and the statistical precision of the median
errors, about $\pm7\%$. Table~\ref{tab:protocol} and Figs.~\ref{fig:inf_fig1}--\ref{fig:inf_tase2} give the
results. The lattice constants are determined to 0.01--0.03\% and the orientations to about $0.01^\circ$, which
places the moir\'e patterns correctly across the images, the amplitudes, $\beta$ and $\gamma$ to 4--30\% when the
lattices are visible in the image, and $z$ to 0.05--0.23~\AA. The least constrained parameters are those of weak
components: the stripe of NiBr$_2$, the CDW of SnTe/NbSe$_2$, and the amplitudes and coupling of TaSe$_2$/HOPG
(50--65\%), whose lattices are seen only through cross terms in a topographic map. No test image failed. These median
errors characterize the method over the whole prior; the error of a given image depends on how visible its
components are, and is estimated by its uncertainties.

\paragraph*{Uncertainties.} For a measured image the true parameters are unknown, and the inference must estimate,
image by image, how far from them each value may lie. The curvature of the real-space likelihood at the optimum
gives standard deviations that are lower bounds, since they
treat the residual as white noise and the model as exact. We calibrate them once per network on the test images
above: the standard deviation of every parameter is multiplied by a factor, the 68th percentile of the ratio
between the actual error and the Laplace standard deviation, so that the scaled interval contains 68\% of the
errors, the fraction of a Gaussian distribution within one standard deviation. The factors (Table~\ref{tab:protocol}) exceed one because the residuals are
spatially correlated (STM artifacts, imperfect model), so that an image contains fewer independent data than
pixels. Determining the factor on one half of the images and applying it to the other half checks that the
coverage holds for new images; with 128 images per half its statistical uncertainty is $\pm0.04$, and the measured
coverages, 0.65--0.72, agree with 0.68. The 68\% intervals of the main text are the calibrated ones, i.e.\
one-standard-deviation error bars.

\paragraph*{Measured images.} Table~\ref{tab:measured} lists the inferred parameters of the images of the main text with
their calibrated 68\% intervals. For TaSe$_2$/HOPG, $\gamma$ trades off against the amplitude of HOPG, which is seen
only through cross terms, and is not constrained by the curvature of the fit; on test images of this system its
median error is 50\%.

\newpage

\begin{table*}[ht!]
\caption{\textbf{Accuracy of the inference on synthetic test images.} 256 test images per system over the priors of
its network, with the STM artifacts of the training; median errors (relative for lattice constants, amplitudes,
$\beta$ and $\gamma$); calibration factors of the Laplace standard deviations, with the cross-validated coverage of the
calibrated 68\% intervals; median time per image on four CPU cores;
median real-space correlation of the reconstruction with the image.}
\label{tab:protocol}
\footnotesize
\setlength{\tabcolsep}{3.5pt}
\begin{tabular}{lcccccccccc}
\toprule
System & lattice const. & orientations & amplitudes & $\beta$ & $\gamma$ & $z$ (\AA) & factors & coverage & time & correlation \\
\midrule
Fig.~1 & 0.01\% & 0.007--$0.012^\circ$ & 4.1\% & 9.8\% & 11.5\% & 0.05 & 2.9--4.3 & 0.65--0.72 & 67~s & 0.91 \\
NiBr$_2$/HOPG & 0.006--0.03\%$^{a}$ & 0.006--$0.015^\circ$$^{a}$ & 12--14\% & 19\% & 24\% & 0.12 & 2.6--6.3$^{a}$ & 0.66--0.70 & 76~s & 0.85 \\
SnTe/NbSe$_2$ & 0.03\%$^{b}$ & 0.004--$0.015^\circ$$^{b}$ & 15--31\% & 10\% & 30\% & 0.19 & 3.7--8.2$^{b}$ & 0.67--0.69 & 146~s & 0.86 \\
TaSe$_2$/HOPG & 0.02\% & $0.015^\circ$ & 65\% & 10\% & 50\% & 0.23 & 2.7--5.0 & 0.66--0.71 & 55~s & 0.86 \\
\bottomrule
\end{tabular}

\raggedright\footnotesize $^{a}$ HOPG and NiBr$_2$; stripe 0.42\%, $0.18^\circ$, factors 8--11.
$^{b}$ SnTe and NbSe$_2$; CDW 1.2\%, $0.6^\circ$, factors 16--76.
\end{table*}

\begin{table*}[ht!]
\caption{\textbf{Inference on the measured images.} Correlations of the reconstruction with the image in real space
and of the logarithmic power spectra, and inferred parameters with their calibrated 68\% intervals.}
\label{tab:measured}
\footnotesize
\begin{tabular}{lccccc}
\toprule
System & correlations & amplitudes & $\beta$ & $\gamma$ & $z$ (\AA) \\
\midrule
NiBr$_2$/HOPG & 0.905 / 0.978 & HOPG 0.45 (0.44--0.47), stripe 0.048 (0.045--0.051) & 6.0 (5.3--6.8) & 1.11 (1.04--1.19) & 4.07 (3.91--4.23) \\
SnTe/NbSe$_2$ & 0.647 / 0.934 & NbSe$_2$ 0.20 (0.16--0.25), CDW 0.027 (0.011--0.067) & 5.5 (4.8--6.4) & 0.41 (0.30--0.56) & 1.91 (1.60--2.23) \\
TaSe$_2$/HOPG & 0.616 / 0.964 & HOPG 0.42 (0.35--0.51), TaSe$_2$ 0.23 (0.21--0.25) & 1.07 (0.96--1.20) & $\approx11$ & 6.5 (5.8--7.2) \\
\bottomrule
\end{tabular}
\end{table*}

\newpage

\newpage

\newpage

\newpage

\newpage

\section{Experimental methods: growth parameters and STM scans}

\textbf{NiBr$_2$}
The NiBr$_2$ islands were grown in UHV by MBE on a HOPG substrate. Before deposition, the HOPG was exfoliated under ambient conditions and outgassed in UHV at \SI{250}{\celsius}. To form monolayer islands, the NiBr$_2$ was thermally evaporated for 40 minutes from a Knudsen cell heated to \SI{415}{\celsius}. During deposition, the substrate was kept at \SI{175}{\celsius} and post-annealed in UHV at \SI{210}{\celsius} for 10 minutes before transfer to the STM head. The images were taken in low temperature STM (CreaTec Fischer and Co. GmbH) operating at \SI{4.7}{\kelvin}.

\textbf{SnTe} We grew ultrathin SnTe films on the freshly cleaved crystal 2H-NbSe$_2$ at room temperature by molecular beam epitaxy (MBE) technique and subsequent postannealing at around \SI{60}{\celsius} for one hour. The sample was grown under ultra-high vacuum (UHV) conditions with a pressure of $\approx 2\times 10^{-9}$ mbar and then was inserted into low-temperature STM head and measured at \SI{4.4}{\kelvin}. STM scans were performed in the constant-current mode by using an etched tungsten tip.

\textbf{1T-TaSe$_2$}
1T-TaSe$_2$ was grown by MBE  on HOPG under ultra-high vacuum conditions. HOPG crystal was cleaved and subsequently out-gassed at $\sim600^\circ$C in UHV. High-purity Ta was evaporated from an electron-beam evaporator. Se was evaporated from a Knudsen cell using Se powder ($99.9\%$, Merck). Before growth, the flux of Ta was calibrated on an Au(111) at $\sim1$ monolayer per hour. The sample was grown at a Se background pressure of $\sim1\times10^{-8}$ mbar for 30 minutes. Before the growth, the HOPG substrate temperature was stabilized at $\sim550^\circ$C.

\newpage
\bibliography{biblio}